\documentclass[aps,prx,reprint,superscriptaddress,nobibnotes,nofootinbib,floatfix,longbibliography]{revtex4-2}
\usepackage[english]{babel}
\usepackage{amsmath,amssymb,amsfonts,graphicx,dsfont}
\usepackage[colorlinks,citecolor=blue,urlcolor=blue,linkcolor=blue]{hyperref}
\usepackage{physics}
\usepackage{xcolor}

\begin{document}
\renewcommand{\topfraction}{.99}
\renewcommand{\textfraction}{.01}
\renewcommand{\floatpagefraction}{.95}
\raggedbottom
\setlength{\textfloatsep}{8pt plus 2pt minus 3pt}
\title{Programmable non-Hermitian relaxation in unitary circuits}

\author{M. Buchhold}
\affiliation{Universit\"at Innsbruck, Institut f\"ur Theoretische Physik,
Technikerstra\ss{}e 21a, 6020 Innsbruck, Austria}

\begin{abstract}
We construct fermionic unitary circuits with programmable non-Hermitian relaxation in physical correlations. We combine coherent hopping with phase gates of random sign to obtain an exact closed sector of two-point coherences at arbitrary filling. Local unitary gates realize any real target propagator for these coherences up to a uniform decay factor, without particle loss or postselection. We give explicit gate constructions for standard models of non-Hermitian band theory, including the non-Hermitian SSH chain, coupled Hatano--Nelson ladders, and two-dimensional models with geometry-dependent and second-order skin effects. We demonstrate the construction by working out coherence and density relaxation in a nearest-neighbor chain, where averaging over the random signs dephases two-site orbitals. Combined with coherent hopping, this dephasing makes coherence propagation nonreciprocal. Changing the sign of the orbital mixing reverses the point-gap winding and switches the localization edge; a sign change across an interior bond localizes the coherence modes there. When the two sites have equal weight in the orbital, the same circuit can protect a moving dark mode at nonzero momentum. Slow scattering near this mode gives current relaxation proportional to $t^{-1/2}$ and superdiffusive growth of the density second moment proportional to $t^{3/2}$ with evolution time $t$. We give measurement protocols for coherence localization and chiral density transport. The asymmetric propagation of coherences persists at short times with density interactions comparable to hopping. On an open chain, the nearest-neighbor fermion gates map directly to local qubit gates, providing a route to implementation on quantum processors.
\end{abstract}

\maketitle
\section{Introduction}

Unitary quantum circuits provide local control over many-body dynamics through gates acting on a few sites or qubits~\cite{hoke2023,iqbal2024,koh2023}. When gate parameters fluctuate between runs, the ensemble-averaged evolution is unital and correlations can relax~\cite{khemani2018,rakovszky2018}. For particle-number-conserving gates, the maximally mixed state in each particle-number sector remains stationary as the gates are varied. We ask how these variations shape relaxation: the direction of coherence propagation, the localization of relaxation modes, and the momentum occupations that remain protected. Controlling these features makes non-Hermitian relaxation a programmable property of the circuit.

Directional propagation connects this problem to the non-Hermitian skin effect. In one-dimensional lattices, asymmetric hopping can localize an extensive set of right eigenmodes at an open boundary~\cite{hatano1997,hatano1997b,yao2018,kunst2018}. The winding of the periodic spectrum around a reference point in the complex plane characterizes the resulting sensitivity to boundaries~\cite{okuma2020,zhang2020,okumasato2023}. When these modes govern the relaxation of observables, their localization can produce chiral damping fronts~\cite{song2019} and boundary-dependent relaxation times~\cite{haga2021,yang2022}. Skin localization has been realized on a digital quantum processor by ancilla postselection~\cite{shen2025}. Other ancilla-based implementations use dilation~\cite{wu2019,naghiloo2019} or linear combinations of unitaries~\cite{edge2026}. Related skin effects occur in fermionic circuits with measurement and feedback~\cite{wangfeedback2024,chahine2026} and in the relaxation of purity in unitary random circuits~\cite{znidaric2022}. Hermitian bosonic chains with parametric driving also support effective asymmetric hopping~\cite{mcdonald2018}. Stochastic hopping can induce skin localization even when the average hopping is symmetric~\cite{longhi2020b}. Dephasing can also generate point-gap topology and asymmetric density and coherence relaxation in number-conserving systems~\cite{chaduteau2026decoherence,chaduteau2026walks}. These results raise the question of how to choose local unitary gates for a prescribed non-Hermitian coherence propagator.

\begin{figure}[t!]
  \centering\includegraphics[width=\linewidth]{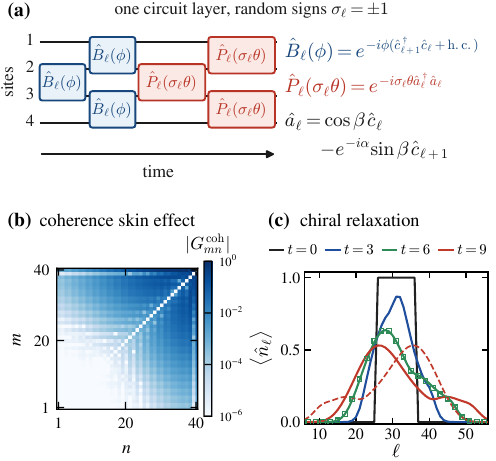}
  \caption{\textbf{Circuit design, coherence skin effect, and chiral relaxation.}
(a)~One circuit layer. Hopping gates act on even and then odd bonds, followed by phase gates in the same order with random signs $\sigma_\ell=\pm1$.
(b)~Coherence skin effect on an open chain of $L=40$ sites. The logarithmic colour scale shows the normalized magnitude $|G^{\mathrm{coh}}_{mn}|$ of the coherence between sites $m$ and $n$. The profile is constructed from the two right eigenvectors of the circuit propagator, as described in Sec.~\ref{sec:sector}. The coherence localizes at the right edge and has zero diagonal. The circuit parameters are $\phi=0.45$, $\theta=0.8$, $\alpha=-\pi/2$, and $\beta=\pi/4$.
(c)~Chiral relaxation of an initially occupied block of eleven sites centred on an open chain of $L=61$ sites. The solid lines show the site occupations $\langle\hat n_\ell\rangle$ from the exact correlation-matrix evolution of the circuit with Hamiltonian hopping at evolution times $t=0,3,6,9$, for $h=1$, $D=0.64$, $\alpha=-\pi/2$, and $\beta=\pi/4$. The dashed line shows the profile at $t=9$ for the opposite orbital phase, $\alpha=\pi/2$. Open squares show the exact result of the averaged gate circuit after $60$ layers, at $\phi=0.1$ and $\cos\theta=e^{-0.064}$, compared with the solid line at $t=6$.}
  \label{fig:one}
\end{figure}

Here we construct local unitary gates that realize any real target propagator for a closed sector of two-point coherences, up to a uniform decay factor and without particle loss or postselection. The construction rotates the input modes, applies random-sign phase gates whose sign average sets the damping of each mode, and then applies a second rotation (Sec.~\ref{sec:synthesis}). Table~\ref{tab:coherence-targets} gives explicit gate constructions for standard non-Hermitian lattice models in one and two dimensions. We demonstrate what this construction lets us control by studying relaxation in two circuit models in a nearest-neighbor chain. One circuit uses layers of hopping and phase gates [Fig.~\ref{fig:one}(a)]; the other combines Hamiltonian hopping with phase gates applied at Poissonian times. Each phase gate rotates a bond orbital, a fixed linear combination of two neighboring site modes. A mixing angle $\beta$ sets their relative amplitudes, while $\alpha$ controls their relative phase. Averaging over the random signs dephases the selected orbitals. We choose the relative phase so that selected coherences evolve independently of the occupations. Their evolution closes exactly at any gate angle and filling.

Coherent hopping and orbital damping interfere in the non-unitary propagator, giving coherences different propagation amplitudes to the left and right~\cite{metelmann2015,metelmann2017,clerk2022,fang2017}. Figure~\ref{fig:one}(b) shows a coherence mode localized at the right edge. With the orbital phase fixed, varying the mixing angle $\beta$ tunes the localization length. As $\beta$ passes through zero, the point gap closes and reopens with the opposite winding, and the coherence modes switch from one edge to the other. The same control works in space: choosing opposite signs of $\beta$ on either side of a bond biases propagation toward that bond from both sides and localizes the coherence modes there, yielding a programmable skin interface~\cite{weidemann2020,longhi2021}.

The same phase gates also shape density relaxation. When both sites contribute equally to the bond orbital, the relative phase $\alpha$ selects a dark momentum whose occupation the phase gates preserve. The rate for scattering out of nearby modes vanishes quadratically at this protected momentum. When the dark mode has a nonzero velocity, nearby modes can travel long distances in the same direction before scattering. The density profile consequently spreads asymmetrically [Fig.~\ref{fig:one}(c)]. Such long flights are the origin of L\'evy transport in models with momentum-dependent dephasing~\cite{wang2024,znidaric2024}. We obtain an exact lattice expression for the density second moment in the circuit with Hamiltonian hopping and derive the long-time laws in both circuits: the transient current decays as $t^{-1/2}$ and the density second moment grows as $t^{3/2}$ with evolution time or circuit depth $t$.

Both effects can be probed through local correlations. To isolate coherence propagation, we compare two preparations that differ only in the sign of an initial coherence. Two-time correlations in the maximally mixed state provide a second route: correlations of local hopping operators track coherence propagation, while density correlations reveal chiral spreading. We find that coherence propagation remains asymmetric at short times with density interactions comparable to hopping. The Jordan--Wigner transformation maps the fermion gates and hopping Hamiltonian to local qubit gates and couplings, providing a route to implementation on quantum processors~\cite{foxen2020,arute2020,morvan2022}. We introduce the circuits in Sec.~\ref{sec:model}, analyze coherence localization and its detection in Sec.~\ref{sec:coh}, derive the density dynamics in Sec.~\ref{sec:dyn}, and provide the general construction rule for a large class of non-Hermitian models in Sec.~\ref{sec:synthesis}.

\section{Microscopic circuit model and ensemble master equation}
\label{sec:model}

We use two fermionic circuits with the same phase gates. The gate circuit applies hopping and phase gates in layers [Fig.~\ref{fig:one}(a)]. The circuit with Hamiltonian hopping applies the phase gates at Poissonian times. Every realization is unitary, and the ensemble evolution is unital and trace preserving.

We consider spinless fermions on a chain of $L$ sites, $\ell=1,\dots,L$, with creation and annihilation operators $\hat c^\dagger_\ell$ and $\hat c_\ell$ obeying $\{\hat c_\ell,\hat c^\dagger_{\ell'}\}=\delta_{\ell\ell'}$, and occupations $\hat n_\ell=\hat c^\dagger_\ell\hat c_\ell$. The gates and hopping Hamiltonian conserve particle number. Unless stated otherwise, $L$ is even and the chain is half filled, $\sum_\ell\hat n_\ell=L/2$. On an open chain the Jordan--Wigner transformation maps the fermion gates and the hopping Hamiltonian exactly to local qubit gates and couplings.

We denote the ensemble density matrix by $\rho$ and its two-point correlation matrix by $G_{mn}=\operatorname{Tr}[\hat c^\dagger_n\hat c_m\rho]$. We derive the evolution of $G$ in both circuits and identify the closed sector of coherences $G^{\mathrm{coh}}$ that carries the skin effect.

\subsection{The gate circuit}
\label{sec:circuits}

On the bond $(\ell,\ell+1)$, the hopping gate is
\begin{equation}
\hat B_\ell(\phi)=e^{-i\phi(\hat c^\dagger_{\ell+1}\hat c_\ell+\mathrm{h.c.})},
\label{eq:bs}
\end{equation}
where $\phi$ controls the particle-transfer probability $\sin^2\phi$.
The bond orbital and its phase gate are
\begin{equation}
\hat a_\ell=\cos\beta\,\hat c_\ell-e^{-i\alpha}\sin\beta\,\hat c_{\ell+1},
\quad
\hat P_\ell(\sigma_\ell \theta)=e^{-i\sigma_\ell \theta\hat a_\ell^\dagger\hat a_\ell}.
\label{eq:orbital}
\end{equation}
The mixing angle $\beta$ sets the relative amplitudes of the two site modes, while $\alpha$ controls their relative phase. The phase gate rotates the bond orbital by $\sigma_\ell\theta$, where $\theta$ is the rotation angle and $\sigma_\ell=\pm1$ is chosen with equal probability. To implement this gate, rotate the two site modes so that one is $\hat a_\ell$, apply the phase to that mode, and undo the rotation~\cite{kivlichan2018,arute2020}.
Reversing the mixing angle obeys the identity
\begin{equation}
  \hat a_\ell(-\beta,\alpha)=\hat a_\ell(\beta,\alpha+\pi).
  \label{eq:orbital-reversal}
\end{equation}

At balanced mixing, $\beta=\pi/4$, the phase gates leave the plane wave at momentum $q_d=\alpha$ untouched on a ring that admits this momentum. Section~\ref{sec:dyn} shows when the hopping gates preserve this dark mode.

Each circuit layer applies the hopping gates followed by the phase gates. In each set, the gates act on even bonds first and then on odd bonds. The orbital parameters $\alpha$ and $\beta$ are fixed, and independent signs $\sigma_\ell$ are drawn anew for each layer.

The orbital occupation is a projector,
$(\hat a_\ell^\dagger\hat a_\ell)^2=\hat a_\ell^\dagger\hat a_\ell$.
The phase gate therefore has the form
$\hat P_\ell(\sigma\theta)=1+(e^{-i\sigma\theta}-1)\hat a_\ell^\dagger\hat a_\ell$.
Averaging over its random sign defines a local channel on the ensemble density matrix $\rho$:
\begin{equation}
  \mathcal P_\ell(\rho)
  =\frac12\sum_{\sigma=\pm1}
  \hat P_\ell(\sigma\theta)\,\rho\,\hat P_\ell(\sigma\theta)^\dagger
  =\rho-(1-\cos\theta)\,\mathcal D_\ell(\rho),
  \label{eq:kickavg}
\end{equation}
where
$\mathcal D_\ell(\rho)=[\hat a_\ell^\dagger\hat a_\ell,[\hat a_\ell^\dagger\hat a_\ell,\rho]]$.
Thus the gate angle sets the orbital dephasing strength. The corresponding hopping-gate channel is
$\mathcal B_\ell(\rho)=\hat B_\ell(\phi)\rho\,\hat B_\ell^\dagger(\phi)$.

The local channels compose into the phase-gate map $\mathcal P$ and the hopping map $\mathcal B$:
\begin{equation}
    \mathcal P=
    \Bigl[\prod_{\ell\,{\rm odd}}\mathcal P_\ell\Bigr]
    \Bigl[\prod_{\ell\,{\rm even}}\mathcal P_\ell\Bigr],\quad
    \mathcal B=
    \Bigl[\prod_{\ell\,{\rm odd}}\mathcal B_\ell\Bigr]
    \Bigl[\prod_{\ell\,{\rm even}}\mathcal B_\ell\Bigr].
\end{equation}
One circuit layer then evolves the ensemble density matrix as
\begin{equation}
  \rho\mapsto\Phi(\rho),
  \qquad
  \Phi=\mathcal P\,\mathcal B.
  \label{eq:Phi}
\end{equation}
The channel is unital and trace preserving. Since every gate conserves particle number, the maximally mixed state in each particle-number sector is stationary.

Each realization follows a Gaussian evolution, while the ensemble state $\rho$ is generally non-Gaussian. The adjoint channel maps fermion bilinears to fermion bilinears, so the evolution of $G$ closes for any initial state and filling~\cite{zunkovic2014,barthel2022} (Appendix~\ref{app:closure}). One circuit layer updates it as
\begin{equation}
  G_{mn}\;\mapsto\;\operatorname{Tr}\!\left[\Phi^\dagger(\hat c^\dagger_n\hat c_m)\,\rho\right],
  \quad \Phi^\dagger=\mathcal B^\dagger\mathcal P^\dagger .
  \label{eq:corr-evolution}
\end{equation}
The hopping gates act as $G\mapsto BGB^\dagger$, where $B$ is the ordered product of the bond matrices
\begin{equation}
  b(\phi)=\begin{pmatrix}\cos\phi&-i\sin\phi\\-i\sin\phi&\cos\phi\end{pmatrix}.
  \label{eq:spgates}
\end{equation}
For a phase gate, write $\hat a^\dagger_\ell\hat a_\ell=\sum_{mn}(P_\ell)_{mn}\hat c^\dagger_m\hat c_n$ with the projector $P_\ell$ onto the bond orbital, which vanishes outside the bond $(\ell,\ell+1)$ and has the block
\begin{equation}
  P_\ell\big|_{(\ell,\ell+1)}=
  \begin{pmatrix}
    \cos^2\beta&-e^{-i\alpha}\sin\beta\cos\beta\\
    -e^{i\alpha}\sin\beta\cos\beta&\sin^2\beta
  \end{pmatrix}.
  \label{eq:Pblock}
\end{equation}
The averaged phase gate acts on $G$ exactly as Eq.~\eqref{eq:kickavg} acts on $\rho$, with $P_\ell$ in place of $\hat a^\dagger_\ell\hat a_\ell$,
\begin{equation}
  \mathcal R_\ell(G)=G-(1-\cos\theta)\,[P_\ell,[P_\ell,G]] .
  \label{eq:phaseG}
\end{equation}
Since $P_\ell$ is a rank-one projector, $P_\ell G P_\ell=\operatorname{tr}(P_\ell G)\,P_\ell$, where $\operatorname{tr}(P_\ell G)=\langle\hat a^\dagger_\ell\hat a_\ell\rangle$ is the occupation of the bond orbital, and Eq.~\eqref{eq:phaseG} becomes
\begin{align}
  \mathcal R_\ell(G)&=M_\ell G M_\ell+\sin^2\theta\,\operatorname{tr}(P_\ell G)\,P_\ell,\nonumber\\
   M_\ell&=\mathds1-(1-\cos\theta)P_\ell,
  \label{eq:phaseG2}
\end{align}
The first term multiplies every coherence between the orbital and the remaining modes by $\cos\theta$; the second restores the occupation of the orbital, which dephasing conserves. One circuit layer is the linear map
\begin{equation}
  G\;\mapsto\;\mathcal R\bigl(BG B^\dagger\bigr),\qquad \mathcal R=\prod_\ell\mathcal R_\ell ,
  \label{eq:Gperiod}
\end{equation}
with the product in the order of the phase gates. For $\cos\theta>0$, write $\gamma_\theta=\log(\cos\theta)$, so that $M_\ell=e^{\gamma_\theta P_\ell}$. The propagation matrices in the first term of Eq.~\eqref{eq:phaseG2} compose into
\begin{equation}
  F=\Big[\prod_\ell M_\ell\Big]B =e^{\gamma_\theta\sum_{\ell\,{\rm odd}}P_\ell}
     e^{\gamma_\theta\sum_{\ell\,{\rm even}}P_\ell}B .
  \label{eq:F}
\end{equation}
In this angle range, $F$ is a non-unitary Floquet operator composed of real-time hopping and imaginary-time orbital damping. The product $F=[\prod_\ell M_\ell]B$ and the matrix channel remain exact at every gate angle (Appendix~\ref{app:closure}). Hopping gates supply coherent propagation and phase gates supply orbital damping. Their interference can make the propagation under $F$ directional. The occupation terms restore the trace lost by this propagation.

At $\alpha=\pm\pi/2$, the circuit obeys a particular structure for every $\beta$: the bond matrices $b(\phi)$, $P_\ell$ and $M_\ell$ have real diagonal and purely imaginary nearest-neighbour entries. This structure gives a closed evolution for the following part of the correlation matrix:
\begin{equation}
  G^{\mathrm{coh}}_{mn}
  \equiv
  \begin{cases}
    \operatorname{Re}G_{mn}, & m-n\ \text{odd},\\
    i\operatorname{Im}G_{mn}, & m-n\ \text{even}.
  \end{cases}
  \label{eq:sector}
\end{equation}
The imaginary hopping entries interchange real and imaginary parts while changing the site separation by one, so conjugation by the bond matrices preserves this selection.

On each bond, the block of $G^{\mathrm{coh}}$ is proportional to $\sigma_x$. It describes a coherence between the orbital $\hat a_\ell$ and its orthogonal partner, with no contribution to either orbital occupation:
$\operatorname{tr}(P_\ell G^{\mathrm{coh}})=0$.
The occupation term in Eq.~\eqref{eq:phaseG2} therefore vanishes on this part of the correlation matrix.
Since each gate preserves this structure, the maps compose in the circuit order to give
\begin{equation}
  G^{\mathrm{coh}}\mapsto F\,G^{\mathrm{coh}}F^\dagger,
  \label{eq:Fsec}
\end{equation}
at any $\phi$, $\theta$, and $\beta$. These selected coherences thus form an exact invariant sector, propagated on both site indices by the non-unitary Floquet operator $F$ of Eq.~\eqref{eq:F}.
In particular, the real nearest-neighbour coherence $\operatorname{Re}\langle\hat c^\dagger_{\ell+1}\hat c_\ell\rangle$ evolves independently of the densities and the imaginary nearest-neighbour coherences, and inherits the boundary localization of $F$.

\subsection{Circuit with Hamiltonian hopping}
\label{sec:poisson}

In the second circuit, hopping is generated by the Hamiltonian
$\hat H_0=\sum_\ell h(\hat c^\dagger_{\ell+1}\hat c_\ell+\mathrm{h.c.})$,
where $h$ is the hopping strength. Evolution on a single bond for a time $t$ gives the hopping gate $\hat B_\ell(ht)$. Each bond receives the same phase gate $\hat P_\ell(\sigma\theta)$ at the times of an independent Poisson process of rate $\eta$, with a fresh sign $\sigma=\pm1$ chosen with equal probability at each kick.

The averaged density matrix obeys, using Eq.~\eqref{eq:kickavg},
\begin{equation}
  \partial_t\rho
  =-i[\hat H_0,\rho]
  -D\sum_\ell\mathcal D_\ell(\rho), \quad D=\eta(1-\cos\theta).
  \label{eq:mek}
\end{equation}
This equation is exact at any kick angle and remains valid when interactions are added to the coherent Hamiltonian (Appendix~\ref{app:closure}).

For quadratic hopping, the adjoint gives a closed evolution equation for the correlation matrix,
\begin{equation}
  \partial_tG
  =-i[H_0,G]
  -D\sum_\ell[P_\ell,[P_\ell,G]],
  \label{eq:poissonG}
\end{equation}
where $H_0$ is the hopping matrix of $\hat H_0$ and $P_\ell$ is defined in Eq.~\eqref{eq:Pblock}. On a ring, the hopping Hamiltonian preserves every plane wave. At balanced mixing, varying $\alpha$ therefore selects which allowed momentum $q_d=\alpha$ remains dark (Sec.~\ref{sec:dyn}).

Writing the double commutator out separates two terms in Eq.~\eqref{eq:poissonG},
\begin{align}
  \partial_tG&=XG+G X^\dagger+2D\sum_\ell\operatorname{tr}(P_\ell G)\,P_\ell,\nonumber\\
  X&=-iH_0-D\sum_\ell P_\ell .
  \label{eq:G}
\end{align}
The first two terms describe the non-Hermitian drift, and the last restores the orbital occupations. This recycling term can change the spectral topology, so the full channel and the drift alone can have different skin effects~\cite{longhi2020unraveling,chaduteau2026lindbladian}. At $\alpha=\pm\pi/2$, the occupation term vanishes on $G^{\mathrm{coh}}$, and $e^{Xt}$ governs its evolution, just as $F$ does in the gate circuit.

The same master equation follows from a Hermitian Hamiltonian with independent real Gaussian white noise coupled to the orbital occupations, with covariance $2D\,\delta_{\ell\ell'}\delta(t-t')$ in the Stratonovich convention~\cite{chenu2017}.

\section{Coherence dynamics and skin localization}
\label{sec:coh}

We begin with the coherences $G^{\mathrm{coh}}$. In both circuits, their evolution closes for $\alpha=\pm\pi/2$ and is governed by an effective non-Hermitian propagator. This dynamics produces a tunable skin effect, with a topological transition between localization at opposite edges controlled by the orbital mixing $\beta$. In the following, we fix $\alpha=-\pi/2$ and vary $\beta$; the case $\alpha=\pi/2$ is included by reversing $\beta$ according to Eq.~\eqref{eq:orbital-reversal}. We derive the coherence modes for the discrete and continuous evolution protocols and connect their localization and topological transition to measurable correlation functions.

\subsection{Floquet spectrum and coherence localization in the gate circuit}
\label{sec:sector}

We start with the gate circuit, where the evolution of $G^{\mathrm{coh}}$ over one period is governed by the non-unitary matrix $F$ in Eq.~\eqref{eq:Fsec}. Since $F$ is generally non-normal, its left and right eigenvectors need not be Hermitian conjugates. We first solve for its right eigenvectors,
\begin{equation}
  Fr_\mu=f_\mu r_\mu,\qquad
  r_\mu=\bigl(r_\mu(1),\dots,r_\mu(L)\bigr)^{\rm T},
  \label{eq:F-eigenproblem}
\end{equation}
where $f_\mu$ is a complex eigenvalue and $r_\mu(\ell)$ the component of the right eigenvector at site $\ell$.

To construct coherence modes from these eigenvectors, we must respect the entry pattern of $G^{\mathrm{coh}}$ in Eq.~\eqref{eq:sector}. In order to do so, we introduce the diagonal matrix
\begin{equation}
  \label{eq:defineZ}Z_{\ell\ell'}=(-1)^\ell\delta_{\ell\ell'}.
\end{equation}
At $\alpha=\pm\pi/2$, every gate matrix has real diagonal and imaginary off-diagonal entries, so that
\begin{equation}
  F^\dagger=ZF^{\rm T}Z,
  \qquad
  r_\mu^{\rm T}ZF^\dagger=f_\mu r_\mu^{\rm T}Z.
\end{equation}
Thus $r_\mu^{\rm T}Z$ is a left eigenvector of $F^\dagger$ with eigenvalue $f_\mu$, and two independent right eigenvectors give
\begin{equation}
  \begin{aligned}
    H^{(\mu\nu)}
      &\equiv
      \bigl(r_\mu r_\nu^{\rm T}
           -r_\nu r_\mu^{\rm T}\bigr)Z,\\
    FH^{(\mu\nu)}F^\dagger
      &=f_\mu f_\nu\,H^{(\mu\nu)}.
  \end{aligned}
  \label{eq:modes}
\end{equation}
These eigenmatrices satisfy $(H^{(\mu\nu)})^{\rm T}=-ZH^{(\mu\nu)}Z$. They have vanishing diagonal and $\operatorname{tr}(P_\ell H^{(\mu\nu)})=0$ on every bond. Section~\ref{sec:synthesis} uses the common real form behind the $Z$ identity to construct more general propagators. Their Hermitian combinations have real entries at odd site separation and imaginary entries at even separation, as required by Eq.~\eqref{eq:sector}. The eigenmatrix $H^{(\mu\nu)}$ decays by the factor $|f_\mu f_\nu|$ per period and rotates by the phase $\arg(f_\mu f_\nu)$. Its spatial structure follows from $r_\mu$ and $r_\nu$: when both accumulate at the same boundary, the coherence eigenmatrix is localized there in both site indices [Fig.~\ref{fig:one}(b)].

We determine the bulk topology of the circuit from its periodic spectrum as $\beta$ is varied. The ordered gate sequence, and hence $F$, is invariant under translation by two sites. We therefore use cells $(2j-1,2j)$, $j=1,\dots,N$, with $N=L/2$, and cell momenta $k=2\pi s/N$, $s=1,\dots,N$. Odd bonds lie inside a cell, so their matrices do not depend on $k$. Even bonds connect neighbouring cells and acquire the phase factors $e^{\pm ik}$. In the cell basis, ordered as odd and even site, the even-bond hopping-gate and averaged phase-gate matrices are
\begin{align}
  b_k&=
  \begin{pmatrix}
    \cos\phi&-i\sin\phi\,e^{-ik}\\
    -i\sin\phi\,e^{ik}&\cos\phi
  \end{pmatrix},\nonumber\\
  M_k(\beta)&=\mathds1-\frac{1-\cos\theta}{2}
  \begin{pmatrix}
    1-\cos2\beta&i\sin2\beta\,e^{-ik}\\
    -i\sin2\beta\,e^{ik}&1+\cos2\beta
  \end{pmatrix}.
  \label{eq:blochblocks}
\end{align}
Writing $b_0=b_{k=0}$ and $M_0(\beta)=M_{k=0}(\beta)$, the odd-bond matrices are $b_0$ and $M_0(\beta+\pi/2)$. The shift in $\beta$ accounts for the reversed order of the bond endpoints in the cell basis. The $2\times2$ Bloch matrix of the complete period is
\begin{equation}
F_k(\beta)=M_0(\beta+\pi/2)M_k(\beta)\,b_0b_k.
  \label{eq:Fbloch}
\end{equation}
Its determinant is $\cos^2\theta$, and its trace $t_\beta(k)\equiv\operatorname{tr}F_k(\beta)$ is given in Appendix~\ref{app:bloch}. The two Floquet bands [Fig.~\ref{fig:coh}(a)] are
\begin{equation}
  f_\pm(k;\beta)=
  \frac{t_\beta(k)\pm
    \sqrt{t_\beta(k)^2-4\cos^2\theta}}{2}.
  \label{eq:floquet-bands}
\end{equation}

\begin{figure}[t!]
  \centering\includegraphics[width=\linewidth]{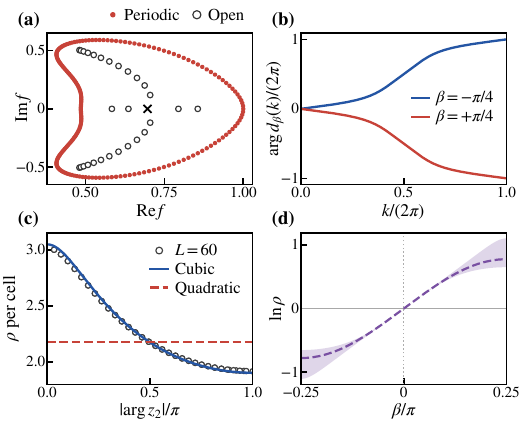}
\caption{\textbf{Floquet topology and skin localization.} Parameters: $\alpha=-\pi/2$, $\phi=0.45$, and $\theta=0.8$.
(a)~Periodic eigenvalues for $L=200$ (dots) and open-chain eigenvalues for $L=28$ (circles) at $\beta=\pi/4$. The cross marks the reference point $f_\star=\cos\theta$.
(b)~Unwrapped phase of $d_\beta(k)=\det[F_k(\beta)-f_\star\mathds1]$. The winding is $+1$ for $\beta=-\pi/4$ and $-1$ for $\beta=\pi/4$.
(c)~Spatial growth factor per cell at $\beta=\pi/4$ as a function of $|\arg z_2|/\pi$. Circles show $\sqrt{|z_2z_3|}$ for an open chain of $L=60$ sites. The solid curve is the cubic estimate, and the dashed line is the quadratic estimate of Eq.~\eqref{eq:rho}.
(d)~Inverse localization length $\ln\rho$ per cell as a function of $\beta$. The shading spans the values across the continuum bands obtained from Eq.~\eqref{eq:floquet-quartic}; the dashed curve is the quadratic estimate $\ln\rho_\beta$ from Eq.~\eqref{eq:floquet-general-growth-estimate}. Positive (negative) values correspond to right-edge (left-edge) localization.}
  \label{fig:coh}
\end{figure}

The topology of this spectrum is determined by its winding around a reference point $f_\star$ outside the bands,
\begin{equation}
  w_\beta(f_\star)=
  \frac{1}{2\pi i}\int_0^{2\pi}dk\,
  \partial_k\log\det[F_k(\beta)-f_\star\mathds1].
  \label{eq:floquet-winding}
\end{equation}
For $0<\phi,\theta<\pi/2$ we choose $f_\star=\cos\theta$. The determinant is
\begin{equation}
  d_\beta(k)
  \equiv\det[F_k(\beta)-\cos\theta\,\mathds1]
  =\cos\theta\,[2\cos\theta-t_\beta(k)].
\end{equation}
The trace formula in Appendix~\ref{app:bloch} gives
\begin{align}
  d_\beta(0)&=4\cos^2\theta\sin^2\phi>0,\nonumber\\
  d_\beta(\pi)&=-\cos\theta(1-\cos\theta)^2\sin^2(2\beta),\nonumber\\
  \operatorname{Im}d_\beta(k)
  &=-\cos\theta\sin\phi\cos\phi\sin^2\theta
    \sin(2\beta)\sin k.
  \label{eq:floquet-winding-proof}
\end{align}
For $\sin2\beta\ne0$, the imaginary part vanishes only at $k=0$ and $k=\pi$, where $d_\beta$ is positive and negative, respectively. For $\sin2\beta>0$ the determinant runs from the positive to the negative real axis through the lower half-plane and returns through the upper half-plane, one clockwise winding; for $\sin2\beta<0$ the orientation is reversed. Hence
\begin{equation}
  w_\beta(\cos\theta)=-\operatorname{sgn}(\sin2\beta).
  \label{eq:floquet-winding-result}
\end{equation}
At $\beta=0$, $d_\beta(\pi)=0$ and the point gap closes. Sweeping $\beta$ through zero reverses the winding and the localization edge at finite gate angles [Fig.~\ref{fig:coh}(b,d)]. A nonzero winding implies a skin effect under open boundaries~\cite{okuma2020,zhang2020}. The boundary localization of the right eigenvectors is inherited by the coherence eigenmatrices through Eq.~\eqref{eq:modes}. We now determine the localized modes.

For an open chain, we remove the hopping gate and the phase gate on $(L,1)$, keeping all other gates unchanged. Away from the ends, we solve $Fr=fr$ with the spatial ansatz
$\boldsymbol r_j=z^{j-1}\boldsymbol v$, where
$\boldsymbol r_j=(r(2j-1),r(2j))^{\rm T}$ and $\boldsymbol v$ is a two-component spinor. This replaces the trace $t_\beta(k)\to t_\beta(z)$ by the substitution $e^{\pm ik}\to z^{\pm1}$ in Eq.~\eqref{eq:Fbloch}. The resulting eigenvalue equation is
\begin{equation}
  0=f^2-f\,t_\beta(z)+\cos^2\theta,
  \label{eq:floquet-quartic1}
\end{equation}
for which $z$ and $f$ have to be determined. For $\sin2\beta\ne0$ and fixed $f$, this gives a quartic equation for $z$, with roots ordered as $|z_1|\le\cdots\le|z_4|$. The corresponding eigenvector is a superposition of all four solutions with coefficients $c_p$,
\begin{equation}
  \boldsymbol r_j
  =\sum_{p=1}^{4}c_p z_p^{j-1}\boldsymbol v_p,
  \label{eq:floquet-open}
\end{equation}
where $\boldsymbol v_p$ is the spinor corresponding to $z_p$. The open boundary conditions are implemented by solving the eigenvalue equation for the two end cells. This gives four conditions for the coefficients $c_p$ (Appendix~\ref{app:bloch}). We collect their coefficients in the $4\times4$ matrix $E(f,N)$, whose rows $q=1,2,3,4$ correspond to sites $1,2,L-1,L$ and whose column $p$ corresponds to the bulk solution with root $z_p$. The linear system is
\begin{equation}
  0=\sum_{p=1}^{4}E_{qp}(f,N)c_p,
  \qquad q=1,\dots,4.
\end{equation}
A nontrivial solution requires $\det E(f,N)=0$. For large $N$, the leading terms of the determinant scale as $(z_3z_4)^N$ and $(z_2z_4)^N$, as shown in Appendix~\ref{app:bloch}. In the limit $N\to\infty$, their balance requires $|z_2|=|z_3|$, which determines the continuum bands~\cite{leethomale2019,yokomizo2019}. The boundary conditions suppress the outer-root contributions relative to the middle-root envelope away from the corresponding ends (Appendix~\ref{app:bloch}). The common modulus $\rho(f)=|z_2|=|z_3|$ therefore determines the interior envelope: $\rho>1$ gives right-edge localization and $\rho<1$ left-edge localization.

In order to obtain an estimate for the localization length at balanced mixing, $\beta=\pi/4$, we drop the $z^{\pm2}$ terms in the determinant. The equal-modulus roots of the remaining quadratic give the common growth factor
\begin{equation}
  \rho_{\pi/4}
  =\left|
    \frac{\tan\phi+\tan^2(\theta/2)}
         {\tan\phi-\tan^2(\theta/2)}
   \right|.
  \label{eq:rho}
\end{equation}
The exact identity $t_{-\beta}(z)=t_\beta(z^{-1})$ exchanges the localization edges. With $\phi=h\tau$ and $\cos\theta=e^{-D\tau}$, Eq.~\eqref{eq:rho} tends to
$\rho_{\pi/4}=|(h+D/2)/(h-D/2)|=e^{\kappa_{\pi/4}}$, recovering the gauge field of the continuous-time effective Hatano--Nelson Hamiltonian. This result provides a good indication of the localization behavior for general gate angles but becomes exact only in the limit of infinitesimal $\phi,\theta$.

At balanced mixing, we improve Eq.~\eqref{eq:rho} for right-localized modes by retaining the $z^2$ term in $t_{\pi/4}(z)$; the omitted $z^{-2}$ contribution is smaller by a factor $\rho^{-4}$. The resulting cubic equation in $z$ gives a mode-dependent growth factor $\rho(f)$ (Appendix~\ref{app:bloch}). At the parameters of Fig.~\ref{fig:coh}(c), this approximation reproduces the continuum growth factors with relative errors below two percent. The opposite edge follows by inversion.

\subsection{Continuous-time spectrum and coherence localization}
\label{sec:gauge}

For the circuit with Hamiltonian hopping, the same coherence matrix $G^{\mathrm{coh}}$ defined in Eq.~\eqref{eq:sector} obeys, at $\alpha=-\pi/2$ and for every $\beta$,
\begin{equation}
  \begin{aligned}
    \partial_tG^{\mathrm{coh}}
    &=XG^{\mathrm{coh}}+G^{\mathrm{coh}}X^\dagger,\\
    G^{\mathrm{coh}}(t)
    &=e^{Xt}G^{\mathrm{coh}}(0)e^{X^\dagger t}.
  \end{aligned}
  \label{eq:wedge}
\end{equation}
With $Z$ defined in Eq.~\eqref{eq:defineZ}, it follows that $ZX^\dagger Z=X^{\rm T}$. Applying the construction of Eq.~\eqref{eq:modes} to the right eigenvectors $Xr_\mu=\lambda_\mu r_\mu$ gives coherence eigenmatrices $H^{(\mu\nu)}$ with eigenvalues $\lambda_\mu+\lambda_\nu$. Their boundary localization is therefore inherited from the right eigenvectors of the non-Hermitian generator $X$.

\begin{figure}[t!]
  \centering
  \includegraphics[width=\columnwidth]{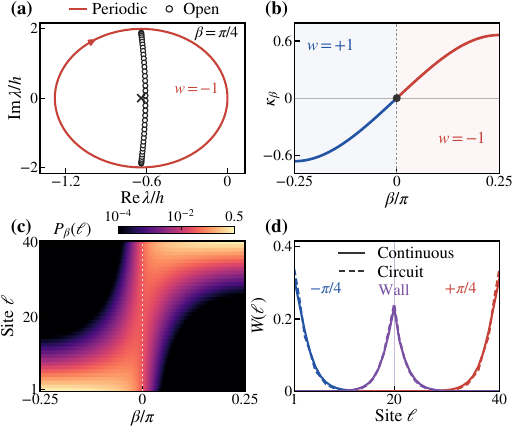}
\caption{\textbf{Coherence skin effect and topological transition in the circuit with Hamiltonian hopping.} Parameters: $h=1$, $D=0.64$, $\alpha=-\pi/2$.
(a)~Periodic spectrum of $X$ (red line) and open-chain eigenvalues (circles) at $\beta=\pi/4$. The cross marks the reference point $-D$, and the arrow follows increasing momentum.
(b)~Imaginary gauge field $\kappa_\beta$ and point-gap winding $w$. As $\beta$ crosses zero, the point gap closes and reopens with the opposite winding.
(c)~Mean site weight $P_\beta(\ell)=L^{-1}\sum_\mu |r_\mu(\ell)|^2/\sum_j|r_\mu(j)|^2$ of the open-chain right eigenvectors of $X$. The eigenvectors switch from the left edge to the right edge as $\beta$ changes sign.
(d)~Mean row weight $W(\ell)=\langle\sum_{\ell'}|H^{(\mu\nu)}_{\ell\ell'}|^2/\|H^{(\mu\nu)}\|_{\rm F}^2\rangle_{\mu<\nu}$ of the coherence eigenmatrices. Uniform $\beta=-\pi/4$ (blue) and $\beta=\pi/4$ (red) localize coherences at opposite edges. A sign change at site $j_0=20$ [Eq.~\eqref{eq:wall}] localizes them at the interface (purple). Solid lines show Hamiltonian hopping; dashed lines show the gate circuit at $\phi=0.45$ and $\theta=0.8$. Open chains have $L=40$ sites and omit the bond $(L,1)$.}
  \label{fig:wall}
\end{figure}

The spectrum follows from the time-independent matrix $X$ of Eq.~\eqref{eq:G}. Writing
\begin{equation}
  \chi_\beta=\frac D2\sin2\beta,
  \label{eq:beta}
\end{equation}
its bulk diagonal is $-D$, and its nearest-neighbour entries are
\begin{equation}
  X_{\ell+1,\ell}=-i(h+\chi_\beta),
  \qquad
  X_{\ell,\ell+1}=-i(h-\chi_\beta).
  \label{eq:Xhop}
\end{equation}
The coherent contribution is identical in both directions, while interference with the orbital damping gives
\begin{equation}
  |X_{\ell+1,\ell}|^2-|X_{\ell,\ell+1}|^2
  =4h\chi_\beta.
  \label{eq:asym}
\end{equation}
Thus $X$ is a Hatano--Nelson matrix~\cite{hatano1997,hatano1997b} with imaginary gauge field
\begin{equation}
  \kappa_\beta
  =\ln\left|\frac{X_{\ell+1,\ell}}{X_{\ell,\ell+1}}\right|
  =\ln\left|\frac{h+\chi_\beta}{h-\chi_\beta}\right|.
  \label{eq:kappa}
\end{equation}
The periodic spectrum is $\lambda_\beta(q)=-2ih\cos q-D[1+\sin2\beta\sin q]$. It traces an ellipse centred at $-D$, with winding $w=-\operatorname{sgn}\kappa_\beta$ about this point for $\kappa_\beta\ne0$~\cite{gong2018,kawabata2019} [Fig.~\ref{fig:wall}(a)]. At $D=2h$ and $\beta=\pi/4$, interference cancels one hopping direction. Spectral winding also controls directional response in driven dissipative arrays~\cite{porras2019,wanjura2020}.

For the open chain, the bond $(L,1)$ is absent, giving end diagonal entries $-D\cos^2\beta$ and $-D\sin^2\beta$. The standard Hatano--Nelson similarity transformation~\cite{hatano1997,hatano1997b}
$S_{\ell\ell'}=e^{\kappa_\beta\ell/2}\delta_{\ell\ell'}$
makes both hoppings of $S^{-1}XS$ equal to $-i\sqrt{h^2-\chi_\beta^2}$ for $|\chi_\beta|<h$, while preserving the diagonal entries. Its eigenvectors $u_\mu$ therefore give the right eigenvectors of $X$ as
\begin{equation}
  r_\mu(\ell)=e^{\kappa_\beta\ell/2}u_\mu(\ell).
  \label{eq:open-ct}
\end{equation}
The exponential factor biases the modes towards the right edge for $\kappa_\beta>0$ and the left edge for $\kappa_\beta<0$. 

Applying the antisymmetrized construction of Eq.~\eqref{eq:modes} gives
\begin{equation}
  XH^{(\mu\nu)}+H^{(\mu\nu)}X^\dagger
  =(\lambda_\mu+\lambda_\nu)H^{(\mu\nu)}.
  \label{eq:modes-ct}
\end{equation}
Every coherence eigenmatrix carries the factor $e^{\kappa_\beta(m+n)/2}$, transferring the skin localization to both site indices. At $\beta=0$, $\kappa_\beta=0$ and the periodic ellipse collapses to a line through $-D$, closing the point gap. Sweeping $\beta$ through zero reverses the winding [Fig.~\ref{fig:wall}(b)] and the localization edge [Fig.~\ref{fig:wall}(c)].

For the open chain, a spatial sign change programs the localization towards an interior site:
\begin{equation}
  \beta_\ell=\beta\ \ (\ell<j_0),\qquad
  \beta_\ell=-\beta\ \ (\ell\ge j_0).
  \label{eq:wall}
\end{equation}
Changing the sign of $\beta_\ell$ leaves every diagonal entry and every bond hopping product unchanged. The wall therefore has exactly the same spectrum as the uniform open chain. For $|\chi_\beta|<h$, the transformation $S_{\ell\ell}=e^{-\kappa_\beta|\ell-j_0|/2}$ maps it to the same reciprocal matrix, giving the coherence eigenmatrices the envelope $e^{-\kappa_\beta(|m-j_0|+|n-j_0|)/2}$. Reversing the wall reverses this envelope and favours localization at the outer boundaries. Such interfaces bind modes of Hatano--Nelson chains~\cite{deng2019,longhi2021}; here they control physical coherences. The circuit with Hamiltonian hopping and the gate circuit localize the coherence modes at the programmed wall [Fig.~\ref{fig:wall}(d)].

\subsection{Preparation and measurement}

\label{sec:stat}

To detect the non-Hermitian skin effect in the circuits of Sec.~\ref{sec:model}, we compare two preparations that differ only in the selected coherences. Their initial correlation matrices are
\begin{equation}
  G_\pm(0)=G(0)\pm\tfrac12\delta G^{\mathrm{coh}}(0).
  \label{eq:paired-preparation}
\end{equation}
Here $G(0)$ is the common background and $\delta G^{\mathrm{coh}}(0)$ obeys the entry pattern of Eq.~\eqref{eq:sector}, with both preparations satisfying $0\le G_\pm(0)\le\mathds1$.

Linearity and the invariance of the coherence sector ensure that their difference, $\delta G=G_+-G_-$, evolves entirely within this sector. For the gate circuit and the circuit with Hamiltonian hopping, respectively,
\begin{equation}
  \begin{aligned}
    \delta G(n)&=F^n\delta G(0)(F^\dagger)^n,\\
    \delta G(t)&=e^{Xt}\delta G(0)e^{X^\dagger t}.
  \end{aligned}
\end{equation}
Measuring the same two-point correlations in both preparations and taking their difference therefore isolates the non-Hermitian coherence dynamics in either protocol.

For a single particle, the paired states can be prepared as
$(\hat c_m^\dagger\pm\hat c_n^\dagger)|0\rangle/\sqrt2$
at odd separation, or
$(\hat c_m^\dagger\pm i\hat c_n^\dagger)|0\rangle/\sqrt2$
at even separation. In a circuit experiment, the same sign sequence can be replayed for both preparations. Averaging their measured differences over the sequences isolates the coherence response. This differential protocol was introduced in Ref.~\cite{chahine2026}.

Spatially resolving $\delta G$ gives the localization profile in both protocols. For an initial coherence between sites $m$ and $n$, its directional bias is measured by comparing coherences at pairs translated by $\pm\Delta R$. In continuous time, balanced mixing and an initial pair centered on the open chain give
\begin{equation}
  \frac{|\delta G_{m+\Delta R,n+\Delta R}(t)|}
       {|\delta G_{m-\Delta R,n-\Delta R}(t)|}
  =e^{2\kappa_\beta\Delta R}.
  \label{eq:ratio}
\end{equation}
The slope of the logarithmic ratio determines $\kappa_\beta$. For general $\beta$, this relation is approached in the bulk of a long chain before end effects become appreciable. The reciprocal-chain derivation is given in Appendix~\ref{app:readout}. For the gate circuit, the same spatially resolved measurement at period $n$ reveals the coherence-mode envelopes and their mode-dependent growth factors derived in Sec.~\ref{sec:sector}.

Alternatively to the previous protocol, one can measure the propagation of a bond signal in a stationary state. We prepare the stationary product state of mean filling $\nu$, $\hat\rho_\nu\equiv 
\prod_{\ell=1}^{L}
\bigl[(1-\nu)(1-\hat n_\ell)+\nu\hat n_\ell\bigr]$. We first choose a bond $(\ell_0, \ell_0+1)$ and measure the bond observable
\begin{equation}
  \hat K_{\ell_0}
  =\hat c_{\ell_0+1}^\dagger\hat c_{\ell_0}+\mathrm{h.c.}.
\end{equation}
Then we evolve the system for $n$ circuit periods or a time $t$ and then measure $\hat K_\ell$ on another bond. The average product of the two outcomes defines the correlation $C_{\ell\ell_0}$.

Let $K_\ell$ denote the coefficient matrix of $\hat K_\ell$, with entries $(K_\ell)_{\ell+1,\ell}=(K_\ell)_{\ell,\ell+1}=1$ and zero otherwise. Its real nearest-neighbour entries have the structure of Eq.~\eqref{eq:sector}. Using $\hat\rho_\nu$, the measured correlations are
\begin{equation}
  \begin{aligned}
    C_{\ell\ell_0}(n)
    &=\operatorname{Tr}
      [\hat K_\ell\Phi^n(\hat K_{\ell_0}\hat\rho_\nu)]\\
    &=\nu(1-\nu)\operatorname{tr}
      [K_\ell F^nK_{\ell_0}(F^\dagger)^n],\\
    C_{\ell\ell_0}(t)
    &=\nu(1-\nu)\operatorname{tr}
      [K_\ell e^{Xt}K_{\ell_0}e^{X^\dagger t}].
  \end{aligned}
  \label{eq:corr}
\end{equation}
Thus the measured signal is governed by the same coherence propagator as in the paired-preparation protocol. For paired preparations with $\delta G(0)=K_{\ell_0}$, the differential bond signals are proportional to these stationary correlations, so both protocols give the same directional ratio. At fixed particle number $N$, the prefactor $\nu(1-\nu)$ is replaced by $N(L-N)/[L(L-1)]$; this factor cancels in the ratio. 

For a given source bond $\ell_0$, define $C_{\pm R}=C_{\ell_0\pm R,\ell_0}$ and write $C_\pm=C_{\pm1}$ for the adjacent bonds. In continuous time, balanced mixing and a source centred on the open chain give
\begin{equation}
  \log\frac{C_{+R}(t)}{C_{-R}(t)}=2\kappa_\beta R.
  \label{eq:stationary-bond-ratio}
\end{equation}
For general $\beta$, this relation is approached in the bulk before end effects become appreciable.

\begin{figure}[t!]
  \centering
  \includegraphics[width=\columnwidth]{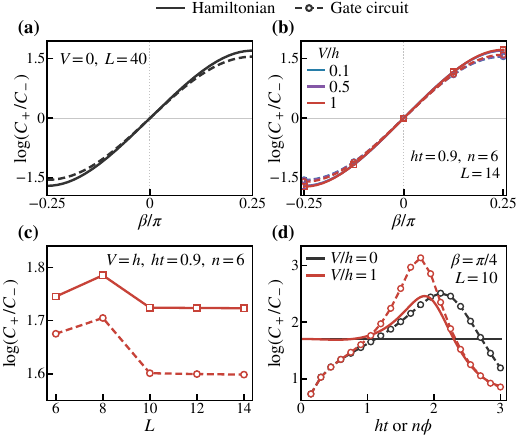}
 \caption{\textbf{Detection of the coherence skin effect with and without interactions.} The plotted ratio $\log(C_+/C_-)$ compares correlations between the first measurement on the source bond and the second measurement on its right ($C_+$) or left ($C_-$) neighbor, see Eq.~\eqref{eq:stationary-bond-ratio}. All chains are open and half filled, with $\alpha=-\pi/2$. Solid lines show Hamiltonian hopping ($h=1$, $D\simeq0.803$); dashed lines show the gate circuit ($\phi=0.15$, $\cos\theta=e^{-D\phi/h}$). Panels (a--c) compare $ht=0.9$ with six gate periods.
(a)~Orbital mixing sweep at $V=0$ on $L=40$ sites.
(b)~The same sweep at $V/h=0.1,0.5,1$. Lines show $L=10$. Squares and circles show $L=14$ for Hamiltonian hopping and the gate circuit, respectively.
(c)~Size dependence at $V=h$ and $\beta=\pi/4$.
(d)~Time dependence at $\beta=\pi/4$ on $L=10$ sites for $V=0$ and $V=h$. The horizontal axis is $ht$ for Hamiltonian hopping and $n\phi$ for the gate circuit; circles show every gate period through $n=20$. The source $\ell_0$ is the odd bond at or left of the chain centre.}
  \label{fig:meas}
  \label{fig:int}
\end{figure}

For the circuit, the identity $(F^n)^*=ZF^nZ$ gives the analytical bond correlation
\begin{equation}
  \begin{aligned}
    C_{\ell\ell_0}(n)
    &=2\nu(1-\nu)(-1)^{\ell+\ell_0}\\
    &\quad\times\det\begin{pmatrix}
      (F^n)_{\ell,\ell_0}&(F^n)_{\ell,\ell_0+1}\\
      (F^n)_{\ell+1,\ell_0}&(F^n)_{\ell+1,\ell_0+1}
    \end{pmatrix}.
  \end{aligned}
  \label{eq:circuit-bond-correlation}
\end{equation}
This expression is exact at every period for both boundary conditions (Appendix~\ref{app:readout}). Figure~\ref{fig:meas}(a) shows the noninteracting log ratio across the mixing-angle transition for both circuits. In the gate circuit the ratio also depends on the number of periods [Fig.~\ref{fig:meas}(d)].

\subsection{Interacting circuits}
\label{sec:int}

The same bond measurements apply when density interactions are added to the coherent gates,
\begin{equation}
  \hat B_\ell^{(V)}
  =\hat B_\ell(\phi)e^{-i\tau V\hat n_\ell\hat n_{\ell+1}},
  \qquad \tau=\phi/h.
  \label{eq:interacting-gate}
\end{equation}
Every realization remains unitary and number conserving, and the maximally mixed state $\hat\rho_N=\hat P_N/d_N$ remains stationary. Writing $\Phi_V$ for the interacting period channel, the directional correlations are
\begin{equation}
  C_\pm(n;V)=\operatorname{Tr}
  [\hat K_{\ell_0\pm1}\Phi_V^n(\hat K_{\ell_0}\hat\rho_N)].
  \label{eq:Cpm}
\end{equation}
Exact propagation of the interacting channel on ten sites at half filling preserves the sign reversal of $\log(C_+/C_-)$ across $\beta=0$ for $V/h=0.1$, $0.5$, and $1$ [Fig.~\ref{fig:meas}(b)]. The directional response therefore survives interactions comparable to the hopping.

In the circuit with Hamiltonian hopping, the coherent Hamiltonian is
\begin{equation}
  \hat H_V=\hat H_0+V\sum_\ell\hat n_\ell\hat n_{\ell+1}.
  \label{eq:HV}
\end{equation}
Define $C_\pm(t;V)$ by replacing $\Phi_V^n$ in Eq.~\eqref{eq:Cpm} with $e^{t\mathcal L_V}$. The bilinear equation no longer closes, and we evolve $\hat K_{\ell_0}\hat\rho_N$ under the full many-body generator. This circuit also retains the reversal. The $L=14$ data in Fig.~\ref{fig:meas}(b) confirm the reversal in both protocols. At $V=h$ and $\beta=\pi/4$, the log ratio varies by less than $0.2\%$ across $L=10,12,14$ in either circuit [Fig.~\ref{fig:meas}(c)]. Its time dependence is shown in Fig.~\ref{fig:meas}(d). The correlations are even in $V$ in both circuits, so their leading corrections are quadratic. The symmetry and expansion are derived in Appendix~\ref{app:readout}.

\section{Dark mode, chiral relaxation, and anomalous transport}
\label{sec:dyn}

We now consider the relaxation of the density sector of the fermion correlation matrix. For balanced phase gates with  $\beta=\pi/4$, the correlation matrix has a dark mode at a momentum $q_d=\alpha$, selected by the orbital phase of the phase gates. The coherent hopping and the phase gates together give this dark mode a velocity, producing chiral relaxation in momentum space and anomalous particle transport.  

\subsection{Dark mode and kinetic equation for momentum relaxation}
\label{sec:dark}
\label{sec:crit}

We start by deriving the dark mode condition and by computing the momentum space relaxation, which yields an exact kinetic equation for the mode occupations in momentum space. To begin, we consider the orbital dephasing caused by the phase gates, which is common to both circuits. On a periodic chain, define
$\hat c_q=L^{-1/2}\sum_\ell e^{-iq\ell}\hat c_\ell$
and $\hat n_q=\hat c_q^\dagger\hat c_q$, with $q=2\pi s/L$,
$s=0,\dots,L-1$. The bond orbital is
\begin{equation}
  \hat a_\ell
  =L^{-1/2}\sum_q e^{iq\ell}
  \bigl[\cos\beta-e^{i(q-\alpha)}\sin\beta\bigr]\hat c_q.
  \label{eq:orbital-fourier}
\end{equation}
For $\beta=\pi/4$, the coefficient of $\hat c_{q_d}$ for momentum
\begin{equation}
  q_d=\alpha
  \label{eq:qd}
\end{equation}
vanishes on each bond. Every phase gate therefore leaves this mode untouched. Its occupation satisfies
\begin{equation}
  [\hat a_\ell^\dagger\hat a_\ell,\hat n_{q_d}]=0,
  \qquad
  \mathcal D_\ell^\dagger(\hat n_{q_d})=0.
\end{equation}
Thus $\hat n_{q_d}$ is a conserved occupation of the dephasing dynamics~\cite{albert2014,buca2012} if $q_d$ is an allowed momentum of the ring. For unequal weights, $|\cos\beta|\ne|\sin\beta|$, the bracket in Eq.~\eqref{eq:orbital-fourier} does not vanish for any real momentum, and there is no plane-wave dark mode.

The same expansion determines how dephasing redistributes the other momentum occupations. At balanced mixing, the continuous-time dephasing generator
$\mathcal L_{\mathrm d}^\dagger=-D\sum_\ell\mathcal D_\ell^\dagger$
acts as
\begin{align}
  \mathcal L_{\mathrm d}^\dagger(\hat n_q)
  &=\sum_{p\ne q}W_{pq}(\hat n_p-\hat n_q),
  \label{eq:kin}\\
  W_{pq}&=\frac{2D}{L}
  [1-\cos(p-\alpha)]
  [1-\cos(q-\alpha)].
  \label{eq:W}
\end{align}
Taking expectation values gives the kinetic equation for $n_q=\langle\hat n_q\rangle$ at any filling. It contains both gain and loss and conserves $\sum_q n_q$. The kernel $W_{qp}=W_{pq}$ is symmetric and vanishes whenever either momentum is $q_d$. 

For the continuous-time circuits, we include the coherent evolution through the hopping Hamiltonian $\hat H_0$. The hopping preserves each momentum occupation
\begin{equation}
  [\hat H_0,\hat n_q]=0,
  \qquad v_q=-2h\sin q.
\end{equation}
The complete evolution equation for the occupations is
\begin{align}
    \partial_t \hat n_q=\mathcal{L}^\dagger_d(\hat n_q)
\end{align}
for the circuit with Hamiltonian hopping. For $v_{q_d}\neq0$ the relaxation favors one direction and becomes chiral. 

For the discrete circuit, the hopping gate also involves coherences between $q$ and $q+\pi$. Applying the adjoint dephasing on these coherences yields
  \begin{align}
    \mathcal L_{\mathrm d}^\dagger
      (\hat c_q^\dagger\hat c_{q+\pi})
    &=-2D\,\hat c_q^\dagger\hat c_{q+\pi}\label{eq:momentum-coherence-dephasing}\\
    &\quad+\frac{2D}{L}\sin(q-\alpha)
      \sum_p\sin(p-\alpha)
      \hat c_p^\dagger\hat c_{p+\pi}.\nonumber
\end{align}

The adjoint action of the hopping gate is
\begin{equation}
  \mathcal B^\dagger(\hat c_q)
  =u_q\hat c_q+w_q\hat c_{q+\pi},
  \label{eq:hopping-momentum-operators}
\end{equation}
with the scalar coefficients
\begin{equation}
  \begin{aligned}
    u_q&=\cos^2\phi-\sin^2\phi\cos(2q)
           -i\sin(2\phi)\cos q,\\
    w_q&=i\sin^2\phi\sin(2q).
  \end{aligned}
  \label{eq:hopping-momentum-coefficients}
\end{equation}
Since $u_{q+\pi}=u_q^*$ and $w_{q+\pi}=w_q$, the occupation and coherence transform as
\begin{align}
  \mathcal B^\dagger(\hat n_q)
  =&|u_q|^2\hat n_q+|w_q|^2\hat n_{q+\pi}+\bigl[u_q^*w_q\hat c_q^\dagger\hat c_{q+\pi}
       +\mathrm{h.c.}\bigr],
  \nonumber\\
  \mathcal B^\dagger(\hat c_q^\dagger\hat c_{q+\pi})
  =&(u_q^*)^2\hat c_q^\dagger\hat c_{q+\pi}
     +|w_q|^2\hat c_{q+\pi}^\dagger\hat c_q
       \nonumber\\&+u_q^*w_q(\hat n_q-\hat n_{q+\pi}).\label{eq:hopping-momentum-density}
\end{align}
The hopping gates therefore convert the momentum coherence into an occupation imbalance and generate coherence from that imbalance.

For the finite-angle phase gates, the adjoint channel is
\begin{equation}
  \mathcal P_\ell^\dagger(\hat O)
  =\hat O-(1-\cos\theta)\mathcal D_\ell^\dagger(\hat O).
  \label{eq:phase-momentum-adjoint}
\end{equation}
Composing these local channels gives the adjoint phase-gate layer $\mathcal P^\dagger$ of Eq.~\eqref{eq:Phi}. The exact circuit kinetic equation is
\begin{equation}
  \langle\hat O\rangle_{n+1}
  =\bigl\langle\mathcal B^\dagger\mathcal P^\dagger(\hat O)\bigr\rangle_n,
  \label{eq:circuit-momentum-kinetic}
\end{equation}
for $\hat O=\hat n_q$ and $\hat c_q^\dagger\hat c_{q+\pi}$, where the averages on the right are taken in the state after period $n$. The adjoint phase-gate layer acts first on the observable, followed by the hopping-gate action above. Translation by two sites ensures that the complete layers close on these two operator families, giving a discrete occupation dynamics at finite $\phi$ and $\theta$.

The hopping gates preserve a dark occupation when $w_{q_d}=0$. For $0<\phi<\pi/2$, this requires $\sin(2q_d)=0$, so the circuit preserves the dark modes at $\alpha=0,\pm\pi/2,\pi$. The modes at $0$ and $\pi$ have zero velocity; the moving dark modes occur at $\alpha=\pm\pi/2$. At these phases, $\Phi^\dagger(\hat n_{q_d})=\hat n_{q_d}$ period by period.

\subsection{Chiral relaxation and L\'evy transport}
\label{sec:transport}
\label{sec:floquet}

We now use the redistribution rates of Eq.~\eqref{eq:W} to determine current relaxation and density spreading. We fix $\beta=\pi/4$ and $\alpha=-\pi/2$, so the protected momentum is $q_d=-\pi/2$ and its velocity is $v_{q_d}=2h$. At these angles, the circuit with Hamiltonian hopping realizes the chiral two-site dephasing model of Ref.~\cite{wang2024}, with the same hopping Hamiltonian and dephased orbital. The L\'evy mechanism and superdiffusive exponent are established there; here we obtain the exact lattice second moment and the corresponding finite-layer circuit dynamics. For Hamiltonian hopping, the scattering rate out of momentum $q$ on an infinite chain is
\begin{equation}
  \Gamma(q)=2D[1-\cos(q-q_d)]
  =D(q-q_d)^2+O[(q-q_d)^4].
  \label{eq:dark-scattering-rate}
\end{equation}
Scattering into the same interval is suppressed by the same quadratic factor. At late times, a window of width $(Dt)^{-1/2}$ around $q_d$ retains a memory of its initial occupation.

\begin{figure}[t!]
  \centering
  \includegraphics[width=\linewidth]{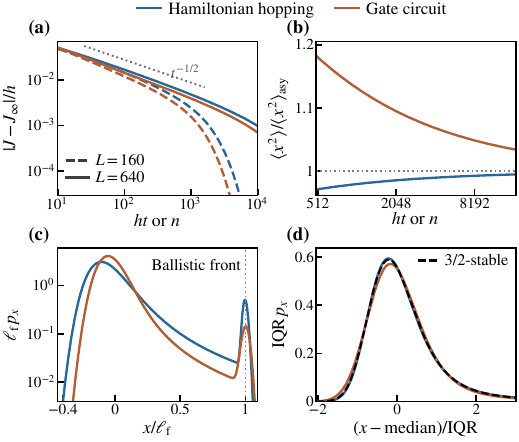}
  \caption{\textbf{Chiral relaxation and density spreading} at $\alpha=-\pi/2$, $\beta=\pi/4$. Blue: Hamiltonian hopping ($h=1$, $D=0.64$); orange: gate circuit ($\phi=0.45$, $\theta=0.8$). (a)~Current relaxation from $n_q(0)=1/2-(1/4)\cos2q$ on rings of $L=160$ (dashed) and $640$ (solid). The grey guide has exponent $-1/2$. (b)~Second moment divided by its leading asymptote: the site moment $\langle x^2\rangle$ divided by the leading term of Eq.~\eqref{eq:x2} for Hamiltonian hopping, and the cell moment divided by one quarter of the leading term of Eq.~\eqref{eq:x2F} for the gate circuit. The dotted line is one. In (a,b), the horizontal axis is $ht$ for Hamiltonian hopping and $n$ for the gate circuit. (c)~Normalized density profiles $p_x$ at $ht=256$ and $n=1024$, scaled by the front position $\ell_{\rm f}=v_{q_d}t$ or $v_d^{\rm F}n$. The dotted line marks the ballistic front, and circuit cell probabilities are displayed per unit site distance. (d)~Normalized stationary density correlations at $ht=16384$ and $n=4096$, centred at the median and scaled by the interquartile width (IQR). The dashed curve is the L\'evy law defined in Eq.~\eqref{eq:levy-characteristic}, with the same centring and scaling. This limit is derived for Hamiltonian hopping. Circuit profiles use a source averaged over a cell and the detected cell density. The numerical data follow from the exact reduced equations, including recycling.}
  \label{fig:transport}
  \label{fig:floquet}
\end{figure}

Figure~\ref{fig:transport}(a) starts from a reflection-symmetric momentum distribution, so the initial current vanishes. The excess occupation near $q_d$ survives longer than its counterpart at the opposite velocity. The shrinking window then gives an algebraic tail in the current $J=L^{-1}\sum_qv_qn_q$:
\begin{equation}
  J(t)-J_\infty\propto t^{-1/2},\qquad
  J_\infty=\frac{v_{q_d}}{L}[n_{q_d}(0)-n_\infty],
  \label{eq:Jt}
\end{equation}
where $n_\infty$ is the average initial occupation of the momenta other than $q_d$. On a finite ring, the power law ends when the window reaches the momentum spacing, at $t\sim L^2/D$.

The same weakly scattered momenta control the spreading of a perturbation initially confined to one site. Let $p_{x\leftarrow y}(t)$ be the normalized density profile obtained by evolving $G_{mn}(0)=\delta_{my}\delta_{ny}$ and reading out $G_{xx}(t)$. We take the initially occupied site to be $y=0$ on an infinite chain and write $p_x(t)=p_{x\leftarrow 0}(t)$.

A density modulation of wavevector $k$ is built from pairs of momenta separated by $k$. Writing these momenta as $q\pm k/2$, we define
\begin{equation}
  m(k,q,t)=L\langle\hat c^\dagger_{q-k/2}\hat c_{q+k/2}\rangle_t.
\end{equation}
On a ring, the momentum average $L^{-1}\sum_q m(k,q,t)$ equals the density Fourier component $\sum_x e^{-ikx}p_x(t)$. The perturbation at $x=0$ gives $m(k,q,0)=1$ for every pair. At $k=0$, $m(0,q,t)=Ln_q(t)$, so its evolution is the momentum redistribution of Eq.~\eqref{eq:kin}. For Hamiltonian hopping on an infinite chain, the exact equation of Appendix~\ref{app:transport} gives, to first order in $k$,
\begin{align}
  \partial_t m(k,q,t)
  &=\sum_{p\ne q}W_{pq}\bigl[m(k,p,t)-m(k,q,t)\bigr]\nonumber\\
  &\quad-ikv_q m(k,q,t)+O(k^2).
  \label{eq:spatial-kinetic}
\end{align}
The first term redistributes momentum with the rates of Eq.~\eqref{eq:W}, while the second propagates each momentum contribution at its band velocity $v_q$. Near $q_d$, the scattering rate vanishes quadratically and the velocity approaches $v_{q_d}=2h$. These weakly scattered modes give rise to the ballistic front near $x=2ht$ in Fig.~\ref{fig:transport}(c).

The initially localized perturbation gives equal weight to every momentum. For each $q$, a fraction $e^{-\Gamma(q)t}$ survives without scattering to another momentum, where $\Gamma(q)$ is the rate in Eq.~\eqref{eq:dark-scattering-rate}. The total unscattered weight, summed over all sites, is therefore
\begin{equation}
  w_{\rm f}(t)
  =\int_{-\pi}^{\pi}\frac{dq}{2\pi}\,e^{-\Gamma(q)t}
  =e^{-2Dt}I_0(2Dt)
  \simeq (4\pi Dt)^{-1/2},
\end{equation}
where $I_0$ is the modified Bessel function of the first kind. At late times, the integral is dominated by momenta close to $q_d$, so the unscattered density is concentrated near the front.

The same scattering rates determine the velocity autocorrelation $C_v(s)$ at lag $s$ for a uniform initial momentum distribution. The exact spatial equation gives the second moment in terms of this autocorrelation (Appendix~\ref{app:transport}):
\begin{align}
  C_v(s)&=2h^2e^{-2Ds}[I_0(2Ds)+I_1(2Ds)],\nonumber\\
  \langle x^2\rangle(t)&=Dt+2\int_0^t ds\,(t-s)C_v(s)\simeq\frac{16h^2}{3\sqrt{\pi D}}\,t^{3/2}.
  \label{eq:x2}
\end{align}
Here $Dt$ is the contribution of direct, symmetric density exchange by dephasing. The slow scattering near $q_d$ gives $C_v(s)\propto s^{-1/2}$, so the spreading is faster than diffusion under local dephasing~\cite{esposito2005,znidaric2010l,znidaric2010,medvedyeva2016}. For the local preparation, $m(0,q,t)=1$ at all times. The average of the term linear in $k$ therefore vanishes because $\sum_q v_q=0$. The mean displacement is zero, even though the profile has a right-moving front and a central peak displaced to the left.

The central peak broadens on a different length scale from the ballistic front. In the Fourier--Laplace solution, integration over momenta near $q_d$ gives a term proportional to $(s+ikv_{q_d})^{3/2}$, where $s$ is the Laplace frequency (Appendix~\ref{app:transport}). This is the origin of the L\'evy scaling of the central profile~\cite{wang2024,zaburdaev2015}:
\begin{equation}
  p_x(t)\simeq\frac1{\ell(t)}
    \mathcal L_{3/2,+}\!\left(\frac{x}{\ell(t)}\right),
  \qquad \ell(t)=hD^{-1/3}t^{2/3}.
  \label{eq:levy-density-scaling}
\end{equation}
The maximally right-skewed L\'evy stable density $\mathcal L_{3/2,+}$ has stability index $3/2$ and characteristic function
\begin{equation}
  \int_{-\infty}^{\infty}\!dy\,e^{-iky}\mathcal L_{3/2,+}(y)
  =e^{-|k|^{3/2}[1-i\,\operatorname{sgn}(k)]}.
  \label{eq:levy-characteristic}
\end{equation}
Its right tail decays as $y^{-5/2}$. The centre broadens as $t^{2/3}$, while the second moment samples the tail out to the ballistic scale $x\sim t$ and grows as $t^{3/2}$. Figure~\ref{fig:transport}(d) compares the central profile with the L\'evy density.

In the gate circuit the exact map in Appendix~\ref{app:transport} propagates the same local perturbation period by period. The moving dark mode belongs to the branch $f_d(k)$ of the one-period matrix $F_k$, where $k$ is the cell momentum. Near $k_d=2q_d$,
\begin{equation}
  \begin{aligned}
    \log f_d(k)&=-\frac{i v_d^{\rm F}}{2}(k-k_d)
                 -c(k-k_d)^2+O[(k-k_d)^3],\\
    v_d^{\rm F}&=\sin(2\phi).
  \end{aligned}
  \label{eq:curv}
\end{equation}
The branch has velocity $v_d^{\rm F}$ in sites per period and damping curvature $c$ given by Eq.~\eqref{eq:curv-explicit}. Its quadratic damping gives a surviving weight proportional to $n^{-1/2}$ near $x=v_d^{\rm F}n$. The same long-lived modes give the current tail in Fig.~\ref{fig:transport}(a), where the hopping-current operator is sampled after each period. For a source averaged over the two sites of the initial cell, the spatial moment follows from the full period map:
\begin{equation}
  \langle x^2\rangle_n
  =\frac{2(v_d^{\rm F})^2}{3\sqrt{2\pi c}}\,n^{3/2}
    +An+O(n^{1/2}).
  \label{eq:x2F}
\end{equation}
Figure~\ref{fig:transport}(b) compares the moments with their leading terms. For the gate circuit, the moment is measured in cells, so its leading coefficient is one quarter of the site coefficient in Eq.~\eqref{eq:x2F}. The density profiles in Fig.~\ref{fig:transport}(c,d) show the front and the skewed centre in both circuits.

Sequential density measurements give direct access to this spreading profile. In the uniform stationary state $\rho_\nu$ of Sec.~\ref{sec:stat}, the connected density correlation satisfies
\begin{equation}
  S_{xy}(t)
  =\langle[\hat n_x(t)-\nu][\hat n_y(0)-\nu]\rangle_{\rho_\nu}
  =\nu(1-\nu)\,p_{x\leftarrow y}(t).
  \label{eq:density-structure-factor}
\end{equation}
The identity also holds at integer periods (Appendix~\ref{app:readout}). For the gate-circuit profiles we average the two possible starting sites in a cell and measure the total occupation of a cell. For the connected correlation of the two cell occupations, the susceptibility is then $2\nu(1-\nu)$. The gate-circuit results here use the angles of Figs.~\ref{fig:coh} and~\ref{fig:wall}(d), so the same circuit exhibits coherence localization and asymmetric density spreading.

\section{General construction of non-Hermitian propagators with unitary gates}
\label{sec:synthesis}

The coherence map in Eq.~\eqref{eq:Fsec} is one instance of a general class of non-Hermitian propagators that can be engineered in unitary circuits. The ingredients are deterministic coherent gates and phase gates with random sign. A sufficient condition for exact closure of the coherence dynamics is that both types of gates admit a common single-particle basis in which (i) every coherent gate has a real orthogonal matrix and (ii) every phase gate rotates an orbital with a real coefficient vector.

In this basis, write $P_\ell=p_\ell p_\ell^{\rm T}$ for the coefficient matrix of the orbital rotated by phase gate $\ell$, with $p_\ell$ real and normalized. Consider the coherence component $G^{\mathrm{coh}}=iA$, where $A$ is real and antisymmetric. A coherent gate with matrix $O$ maps $A$ to $OAO^{\rm T}$, preserving real antisymmetry. For a phase gate, the occupation term in Eq.~\eqref{eq:phaseG2} vanishes because
\begin{equation}
  \operatorname{tr}(P_\ell G^{\mathrm{coh}})
  =i\,p_\ell^{\rm T}A p_\ell=0.
\end{equation}
The averaged phase gate therefore maps $A$ to $M_\ell A M_\ell^{\rm T}$ with $M_\ell=\mathds{1}-(1-\cos\theta_\ell)P_\ell$, which also preserves real antisymmetry. Since the signs are independent, the averaged maps compose in the circuit order. The resulting coherence map is $A\mapsto FAF^{\rm T}$, where $F$ is the ordered product of the $O$ and $M_\ell$ matrices.

Both circuits of Sec.~\ref{sec:model} have this structure after the unitary change of basis $U_{\ell m}=(-i)^\ell\delta_{\ell m}$. At $\alpha=\pm\pi/2$, the hopping gate matrices and orbital projectors are real in this basis. The Hamiltonian hopping generator $-iUH_0U^\dagger$ is real and antisymmetric, so the coherent evolution in the second circuit is also real orthogonal. The coherences of Eq.~\eqref{eq:sector} take the form $UG^{\mathrm{coh}}U^\dagger=iA$. For the gate circuit, reality of $UFU^\dagger$ is equivalent to $F^*=ZFZ$ in the site basis, with $Z=U^2$ from Eq.~\eqref{eq:defineZ}.

In this basis, the bond matrix of Eq.~\eqref{eq:spgates} takes the form
\begin{equation}
  R_\ell(\phi)=
  \begin{pmatrix}
    \cos\phi & \sin\phi\\
    -\sin\phi & \cos\phi
  \end{pmatrix},
  \label{eq:Rl}
\end{equation}
a rotation on sites $\ell$ and $\ell+1$. A phase gate on the single-site orbital $\hat a_\ell=\hat c_\ell$, obtained by setting $\beta=0$ in Eq.~\eqref{eq:orbital}, gives the diagonal factor $D_\ell(\theta_\ell)=\mathrm{diag}(1,\dots,\cos\theta_\ell,\dots,1)$ after sign averaging. At $\theta_\ell=\pi$, both signs give the same gate $e^{i\pi\hat n_\ell}$, which flips the sign of component $\ell$.

These gates realize any real target matrix $F_{\rm tar}$ up to a uniform decay factor. Let $s$ be the larger of one and the largest singular value of $F_{\rm tar}$. Then $F=F_{\rm tar}/s$ has singular values in $[0,1]$. Write its singular value decomposition as
\begin{equation}
  F=O_1 S O_2^{\rm T},
  \qquad S=\mathrm{diag}(s_1,\dots,s_L),
  \label{eq:synthesis-svd}
\end{equation}
with $O_1$ and $O_2$ real orthogonal. A rectangular rotation mesh implements each orthogonal factor using $L(L-1)/2$ nearest-neighbour rotations in at most $L$ layers, together with diagonal sign flips~\cite{clements2016}. The circuit applies $O_2^{\rm T}$ first, then $S$, then $O_1$. Commuting a sign flip past a rotation reverses the rotation angle if the flip acts on one of the two sites. We can therefore collect the sign flips in the middle layer and implement the resulting signed diagonal entries $\pm s_\ell$ with onsite phase gates satisfying $\cos\theta_\ell=\pm s_\ell$.

The block implements $A\mapsto FAF^{\rm T}$ in at most $2L+1$ layers. Relative to the target evolution, repeating the block $n$ times multiplies every coherence by the same factor $s^{-2n}$. The scaling leaves the right eigenvectors and their localization unchanged and preserves the point-gap winding about the correspondingly scaled reference point. Each elementary factor has operator norm at most one, which is why the circuit implements the normalized matrix $F$. The circuit layer of Sec.~\ref{sec:circuits} is another such product, with phase gates acting on bond orbitals.

Noise-induced skin effects in dephasing models can be carried by relaxation bands generated by the recycling term~\cite{chaduteau2026decoherence,chaduteau2026walks}. Non-Hermitian synthesis has also been proposed using stochastic Floquet engineering with postselection~\cite{guo2026}, and using noise averaging with quantum error mitigation that cancels recycling through signed statistical weights~\cite{kuji2026}. In the present construction, $p_\ell^{\rm T}A p_\ell=0$ makes recycling vanish on the selected coherence sector itself. The prescribed propagator is therefore obtained from the ordinary ensemble average of unitary gates.

\begin{table*}[t]
  \centering
  \caption{Exact constructions of non-Hermitian lattice generators in the coherence sector. The orbitals are written in the site basis, and the rates use the convention of Eq.~\eqref{eq:G}. For the first four rows, the basis change multiplies one sublattice by $-i$. For the geometry-dependent model, $U_{(x,y),(x,y)}=(-i)^x$. The last row uses the site basis directly.}
  \label{tab:coherence-targets}
  \renewcommand{\arraystretch}{1.15}
  \begin{tabular}{@{}p{0.19\textwidth}p{0.26\textwidth}p{0.30\textwidth}p{0.16\textwidth}@{}}
    \hline\hline
    Model & Target and coherent part & Dephased bond orbitals and rates
    & Onsite rates; $\mu$ \\
    \hline
    \raggedright Hatano--Nelson chain~\cite{hatano1997,hatano1997b}
    & \raggedright $(h_{ij},g_{ij})=(h,g)$ on all bonds, $g>0$.
    & \raggedright $(\hat c_i-i\hat c_j)/\sqrt{2}$ on all bonds, rate $2g$.
    & \raggedright $g$ at each end; $\mu=2g$. \tabularnewline[2pt]

    \raggedright Non-Hermitian SSH chain~\cite{yao2018}
    & \raggedright $(t_1,g)$ on $A_n\to B_n$ and $(t_2,0)$ on $B_n\to A_{n+1}$, $g>0$.
    & \raggedright $(\hat c_{A_n}-i\hat c_{B_n})/\sqrt{2}$ on each intracell bond, rate $2g$.
    & \raggedright None for complete cells; $\mu=g$. \tabularnewline[2pt]

    \raggedright Critical skin effect in a ladder~\cite{li2020critical}
    & \raggedright $(h,g)$ on the upper leg, $(h,-g)$ on the lower leg, and $(t_\perp,0)$ on rungs, $g>0$.
    & \raggedright $(\hat c_i-i\hat c_j)/\sqrt{2}$ on the upper leg and $(\hat c_i+i\hat c_j)/\sqrt{2}$ on the lower leg, both at rate $2g$.
    & \raggedright $g$ at each leg end; $\mu=2g$. \tabularnewline[2pt]

    \raggedright Two-dimensional Hatano--Nelson model~\cite{hu2025higherdim}
    & \raggedright $(h_d,g_d)$ on bonds along axis $d=x,y$.
    & \raggedright $(\hat c_i-i\,\operatorname{sgn}(g_d)\hat c_j)/\sqrt{2}$ on bonds along $+d$ with $g_d\ne0$, rate $2|g_d|$.
    & \raggedright $|g_d|$ per missing neighbour along $d$; $\mu=2(|g_x|+|g_y|)$. \tabularnewline[2pt]

    \raggedright Geometry-dependent skin effect~\cite{zhang2022higherdim}
    & \raggedright $H_{\rm tar}=J_xT_x+iJ_yT_y$ and $H=J_xT_x$, where $T_x,T_y$ connect horizontal and vertical neighbours and $J_y>0$.
    & \raggedright $(\hat c_i-\hat c_j)/\sqrt{2}$ on vertical bonds, rate $2J_y$.
    & \raggedright $J_y$ per missing vertical neighbour; $\mu=2J_y$. \tabularnewline[2pt]

    \raggedright Second-order skin effect~\cite{kawabata2020secondorder}
    & \raggedright Eq.~\eqref{eq:synthesis-second-order}; $H$ consists of the three Pauli-matrix terms.
    & \raggedright $(\hat c_i+\hat c_j)/\sqrt{2}$ on horizontal bonds joining the same orbital in neighbouring cells, rate $\lambda$.
    & \raggedright $\lambda/2$ per missing horizontal neighbour, per orbital; $\mu=\lambda-\gamma$. \tabularnewline
    \hline\hline
  \end{tabular}
\end{table*}

In continuous time the same rule gives $\partial_t A=XA+AX^{\rm T}$ with $X=K-\sum_j D_j P_j$, where $K$ is a real antisymmetric coherent generator, $P_j$ are real rank-one orbital projectors, and $D_j\ge0$ are their dephasing rates. For any real target generator $X_{\rm tar}$, take $K$ to be its antisymmetric part and let $Y$ be its symmetric part. Choosing $\mu\ge\max\{0,\lambda_{\max}(Y)\}$ makes $\mu\mathds{1}-Y$ positive semidefinite. Its spectral decomposition gives the projectors and rates, yielding $X=X_{\rm tar}-\mu\mathds{1}$. This shift multiplies the target coherence evolution by the uniform factor $e^{-2\mu t}$. The spectral decomposition proves existence and can yield orbitals spread across the lattice; the construction below uses bond and site orbitals for nearest-neighbour targets.

Table~\ref{tab:coherence-targets} applies the construction to standard non-Hermitian lattice Hamiltonians. Write the target as $H_{\rm tar}=H-i\Gamma_{\rm tar}$, with $H$ and $\Gamma_{\rm tar}$ Hermitian. The coherent evolution is generated by $H$. To realize the remaining term, we dephase orbitals whose projectors, weighted by their rates, sum to $\Gamma_{\rm tar}+\mu\mathds{1}$, where $\mu$ is a uniform decay shift.

For a bond $i\to j$ with $(\Gamma_{\rm tar})_{ij}\ne0$, use the balanced orbital $(\hat c_i-e^{-i\alpha_{ij}}\hat c_j)/\sqrt{2}$ with
\begin{equation}
  D_{ij}=2|(\Gamma_{\rm tar})_{ij}|,\qquad
  e^{-i\alpha_{ij}}=-\frac{(\Gamma_{\rm tar})_{ij}}{|(\Gamma_{\rm tar})_{ij}|}.
\end{equation}
The bond projector weighted by $D_{ij}$ reproduces the off-diagonal entry and adds $D_{ij}/2$ to each of the two diagonal entries. Dephasing the site mode $\hat c_i$ supplies the remainder,
\begin{equation}
  d_i=(\Gamma_{\rm tar})_{ii}+\mu
      -\sum_{j\ne i}|(\Gamma_{\rm tar})_{ij}|,
\end{equation}
with $\mu\ge0$ chosen so that all $d_i$ are nonnegative. The resulting generator is $X=-iH_{\rm tar}-\mu\mathds{1}$. In the basis $U$ specified in the caption, $-iUHU^\dagger$ is real antisymmetric, so the coherent evolution $e^{-itUHU^\dagger}$ is real orthogonal. The orbital projectors are real in the same basis.

In the first four rows, the pair $(h_{ij},g_{ij})$ specifies the target entries $(H_{\rm tar})_{ji}=h_{ij}+g_{ij}$ and $(H_{\rm tar})_{ij}=h_{ij}-g_{ij}$ on the bond $i\to j$. The coherent part is $h_{ij}$ in both directions, and the target has zero onsite energies. Bonds along a chain or ladder leg point to the right; on the two-dimensional square lattice they point along $+x$ or $+y$.

The second-order model in the last row uses the two-orbital target~\cite{kawabata2020secondorder}
\begin{align}
  H_{\rm tar}(\mathbf k)
  &=\lambda\sin k_x\,\sigma_z
    +(\gamma+\lambda\cos k_y)\sigma_y \nonumber\\
  &\quad+\lambda\sin k_y\,\sigma_x
    -i(\gamma+\lambda\cos k_x)\mathds{1},
  \label{eq:synthesis-second-order}
\end{align}
where the Pauli matrices act on the two orbitals in each cell and $\lambda>|\gamma|$.

In the second-order model, the bond projectors give $\lambda(1+\cos k_x)\mathds{1}$ in the bulk. Onsite dephasing maintains the diagonal $\lambda$ at the boundary. Since the target already contains $\Gamma_{\rm tar}=(\gamma+\lambda\cos k_x)\mathds{1}$, the added decay is $\lambda-\gamma$. With Bloch waves proportional to $e^{i\mathbf{k}\cdot\mathbf{r}}$, the horizontal part of $X$ has hopping amplitude $-\lambda$ along $-x$ for the $\sigma_z=+1$ orbital and along $+x$ for the $\sigma_z=-1$ orbital.

The geometry-dependent skin effect~\cite{zhang2022higherdim} lets us switch coherence localization on or off by changing the lattice cut while keeping the bulk gates fixed.
Let $T_x$ and $T_y$ be the adjacency matrices of the horizontal and vertical nearest-neighbour bonds in a finite region of the square lattice. The target is $H_{\rm tar}=J_xT_x+iJ_yT_y$ with $J_x,J_y>0$. The example of Ref.~\cite{zhang2022higherdim} has $J_x=1$ and $J_y=1/2$.

We use Hamiltonian hopping $J_x$ on the horizontal bonds and dephase the orbital $(\hat c_i-\hat c_j)/\sqrt{2}$ on each vertical bond at rate $2J_y$. Each vertical bond gives $+J_y$ in both off-diagonal entries of $X$ and $-J_y$ on each of its two sites. We add onsite dephasing at rate $J_y$ for each missing vertical neighbour, so every site has the same diagonal damping. The resulting generator is
\begin{equation}
  X=-iJ_xT_x+J_yT_y-2J_y\mathds{1}
   =-iH_{\rm tar}-2J_y\mathds{1}.
\end{equation}
The change of basis $U_{(x,y),(x,y)}=(-i)^x$ makes the horizontal hopping generator real and leaves the vertical orbital projectors real. The coherence sector therefore closes exactly. The uniform shift contributes a factor $e^{-4J_yt}$ to the coherence map and leaves the right eigenvectors unchanged.

On an axis-aligned rectangle, $T_x$ and $T_y$ share a basis of extended standing waves. On a diagonal strip bounded by lines of constant $u=x+y$, both kinds of bond connect neighbouring values of $u$. Fourier transforming along the edge with $e^{ik_\parallel y}$ at fixed $u$ gives transverse hoppings $J_x+iJ_ye^{\pm ik_\parallel}$. Their squared moduli differ by $-4J_xJ_y\sin k_\parallel$, so the hopping is asymmetric at generic $k_\parallel$ and reversing $k_\parallel$ exchanges the preferred edge. In the fully open triangular geometry of Ref.~\cite{zhang2022higherdim}, the same bulk Hamiltonian exhibits skin localization. The circuit changes only the cut and the onsite dephasing required at the new boundary.

\section{Discussion}
\label{sec:disc}

We have shown how to realize non-Hermitian relaxation of physical coherences with local unitary gates. Coherent rotations and phase gates of random sign give an exact sector of two-point coherences whose propagator can be chosen as any real matrix up to a uniform decay factor, without particle loss or postselection. Table~\ref{tab:coherence-targets} gives explicit gate constructions for standard non-Hermitian lattice models in one and two dimensions. The nearest-neighbor chain demonstrates what this construction lets us control: reversing the orbital mixing switches the localization edge, while choosing opposite signs of the mixing on either side of a bond can localize the coherence modes there. Paired preparations and stationary two-time bond correlations give direct access to this dynamics, and the directional bond signal persists at short times with density interactions comparable to hopping. With equal orbital weights, the same phase gates protect a moving dark mode. Slow scattering near this mode gives algebraic current relaxation and superdiffusive density spreading. Uniform onsite dephasing removes the momentum protection while leaving the coherence eigenmodes unchanged.

The construction can be implemented directly with fermions, since both the hopping and the orbital phase gates act on neighboring sites. For a digital implementation, qubits offer a natural route: on an open chain, the Jordan--Wigner transformation maps both types of gates to operations on neighboring qubits. The observables used to detect the two effects are local in the qubit representation as well. The fermion occupation is read out through the local $Z$ magnetization, while the real part of a nearest-neighbor coherence is measured through the $XX+YY$ correlation on that bond. Programmable qubit processors can thus probe chiral magnetization relaxation and coherence skin localization at finite filling using local unitary gates and spin measurements, without postselection. Stochastic unitary simulation of non-Hermitian dynamical topology has also been demonstrated on an NMR processor~\cite{lin2022stochastic}. In the one-particle sector, the fermionic circuit is a quantum walk that can be implemented with optical couplers and phase modulators in time-multiplexed fiber loops~\cite{regensburger2012,longhi2024}. Photonic walks already allow control of dephasing alongside independently imposed gain or loss~\cite{yang2026,wang2026resilience}. Interference between output modes gives access to the coherence profile in that setting.

The common real basis in Sec.~\ref{sec:synthesis} is what makes the orbital occupation term vanish on the selected coherences. A potential extension would be to identify a condition for exact closure for complex propagators on the same fermionic modes. The chain also gives a starting point for controlling coherences during relaxation. In continuous time, changing the position of a static sign wall relocates the coherence modes without changing their spectrum. The dynamical question is whether a coherence perturbation can follow a wall moved during the evolution. At fixed gate parameters, the spatial structure of the modes instead enters through the overlap of an initial coherence with the left relaxation modes. This raises the question whether the location of a preparation can change the order of relaxation enough that a state initially farther from stationarity relaxes sooner, as in the quantum Mpemba effect~\cite{carollo2021,zhang2026}. Interactions raise a different problem. The directional bond signal persists at short times, whereas the long-time density laws were derived for a noninteracting chain with a protected momentum. Determining what sets the lifetime of the dark-mode contribution and how this affects the asymptotic density spreading might be the right question to study for the interacting circuit. Finally, the skin effect established here concerns ensemble-averaged coherences. Whether it has consequences for entanglement growth in individual unitary realizations remains open; related questions have been studied in open systems and under conditioned non-Hermitian evolution~\cite{okumasato2021,gopalakrishnan2021,kawabata2023}.

\begin{acknowledgments}
M.\,B. thanks Y.~Minoguchi for fruitful discussions. M.~B. acknowledges support from the Austrian Science Fund (FWF) quantA Cluster of Excellence, and from the DFG Collaborative Research Center (CRC) 183, Project No.~277101999, project B01. 

The author used OpenAI’s GPT-6 and Anthropic’s Claude Fable 5.1 to assist with the literature review and manuscript preparation, benchmark analytical and numerical calculations, and write code for the plots. The author directed the work, checked the cited sources, derivations, and numerical results, and remains solely responsible for the integrity, originality, and content of the paper.
\end{acknowledgments}

\section*{Data availability}
The data supporting the figures are available from the author upon reasonable request.

\appendix

\section{Exact reduced dynamics}
\label{app:closure}

For number-conserving bilinears $\hat A=\sum_{mn}A_{mn}\hat c_m^\dagger\hat c_n$ and $\hat B=\sum_{mn}B_{mn}\hat c_m^\dagger\hat c_n$, the fermionic algebra gives
\begin{equation}
 [\hat A,\hat B]=\sum_{mn}[A,B]_{mn}\hat c_m^\dagger\hat c_n.
\end{equation}
Applying this identity twice to the orbital occupations gives Eq.~\eqref{eq:poissonG}. Quadratic unitary conjugations also preserve bilinears, giving the finite-period map~\eqref{eq:Gperiod}. Both reductions hold for any initial state and filling, as in the general closure results for Hermitian quadratic Lindblad operators~\cite{zunkovic2014,barthel2022}. Related closures underlie the correlation dynamics of noisy free fermions~\cite{bauer2017,bernard2019,hruza2023,costa2026}.

The fermionic projector identity used in Eq.~\eqref{eq:kickavg} gives the Poisson generator $-D\sum_\ell\mathcal D_\ell$ with $D=\eta(1-\cos\theta)$ at any kick angle. This density-matrix identity remains valid with interactions in the coherent Hamiltonian, while bilinear closure applies to the noninteracting problem.

For the Floquet representation, $M_\ell=(\mathds1-P_\ell)+\cos\theta P_\ell$. At negative cosine it factors as $e^{-i\pi P_\ell}e^{\log|\cos\theta|P_\ell}$; at zero cosine it is $\mathds1-P_\ell$. The exact matrix channel therefore covers all gate angles.

At $\alpha=\pm\pi/2$, the identity $F^\dagger=ZF^{\rm T}Z$ maps $G^{\mathrm{coh}}Z$ to $F(G^{\mathrm{coh}}Z)F^{\rm T}$. A Schur triangularization of $F$ triangularizes this map on antisymmetric matrices, with eigenvalues $f_\mu f_\nu$, $\mu<\nu$, including algebraic multiplicities. For a complex eigenmatrix $H=H^{(\mu\nu)}$, the physical Hermitian combination $H+H^\dagger$ evolves as
\begin{equation}
 (f_\mu f_\nu)^nH+[(f_\mu f_\nu)^*]^nH^\dagger.
\end{equation}

\section{Circuit spectrum and boundary localization}
\label{app:bloch}

\subsection{Bulk spatial equation}

We use the cell basis and gate order of Sec.~\ref{sec:sector},
with $\alpha=-\pi/2$, variable $\beta$, and $N=L/2$.
For the Floquet analysis below, $0<\phi,\theta<\pi/2$. We write
\begin{equation}
  \begin{aligned}
    c&=\cos\theta,\qquad u=\cos\phi,\qquad v=\sin\phi,\\
    d_1&=1-(1-c)\cos^2\beta,\\
    d_2&=1-(1-c)\sin^2\beta,\\
    s&=(1-c)\sin\beta\cos\beta.
  \end{aligned}
  \label{eq:floquet-coefficients}
\end{equation}
Thus $d_1d_2-s^2=c$, $d_1+d_2=1+c$, and
$M_0(\beta+\pi/2)=\left(\begin{smallmatrix}d_1&is\\-is&d_2\end{smallmatrix}\right)$.
For the bulk coefficients, define
\begin{equation}
  \begin{aligned}
    A_\beta&=(d_1v-su)(d_2v-su),\\
    B_\beta&=(d_1v+su)(d_2v+su),\\
    R_\beta&=s^2v^2.
  \end{aligned}
  \label{eq:floquet-bulk-coefficients}
\end{equation}
The trace of Eq.~\eqref{eq:Fbloch} is
\begin{align}
  t_\beta(k)
  ={}&2d_1d_2u^2-(A_\beta+B_\beta)\cos k
  \nonumber\\
     &+2R_\beta\cos2k+i(B_\beta-A_\beta)\sin k.
  \label{eq:floquet-trace}
\end{align}
Using $B_\beta-A_\beta=\sin^2\theta\,uv\sin2\beta$ gives
the identities in Eq.~\eqref{eq:floquet-winding-proof}.

For a spatial solution
$\boldsymbol r_j=z^{j-1}\boldsymbol v$, define $b(z)$
and $M(z;\beta)$ by replacing $e^{\pm ik}$ with
$z^{\pm1}$ in Eq.~\eqref{eq:blochblocks}. The matrix
\begin{equation}
  F(z;\beta)=M_0(\beta+\pi/2)M(z;\beta)b_0b(z)
\end{equation}
then gives the eigenvalue equation away from the ends.
Its determinant is $\cos^2\theta$, and its trace is
\begin{align}
  t_\beta(z)
  ={}&2d_1d_2u^2-A_\beta z-B_\beta z^{-1}
  \nonumber\\
     &+R_\beta(z^2+z^{-2}).
  \label{eq:floquet-laurent}
\end{align}
Because the period is invertible in the stated angle
range, $f\neq0$. Equation~\eqref{eq:floquet-quartic1}
is therefore equivalent to the quartic equation
\begin{align}
  0={}&R_\beta z^4-A_\beta z^3
  \nonumber\\
     &+\left(2d_1d_2u^2-f-\frac{c^2}{f}\right)z^2
  \nonumber\\
     &-B_\beta z+R_\beta.
  \label{eq:floquet-quartic}
\end{align}
For $\sin2\beta\ne0$, its four roots have product one. At $\sin2\beta=0$, the spatial equation reduces to a quadratic. For each root $z_p$,
choose a normalized two-component vector
$\boldsymbol v_p$ satisfying
\begin{equation}
  [F(z_p;\beta)-f\mathds1]\boldsymbol v_p=0.
\end{equation}
The four solutions give Eq.~\eqref{eq:floquet-open}.

\subsection{Physical boundary equations}

For the open chain, $F$ denotes the finite product
with the hopping gate and phase gate on $(L,1)$
omitted. Let $r^{(p)}$ be the $L$-component trial vector
whose cell $j$ is $z_p^{j-1}\boldsymbol v_p$.
The boundary matrix of Sec.~\ref{sec:sector} is
\begin{equation}
  \begin{aligned}
    E_{qp}(f,N)&=\bigl[(F-f\mathds1)r^{(p)}\bigr]_{\ell_q},\\
    (\ell_1,\ell_2,\ell_3,\ell_4)&=(1,2,L-1,L).
  \end{aligned}
  \label{eq:floquet-boundary-definition}
\end{equation}
Thus the rows are the four physical end-site equations,
while column $p$ corresponds to root $z_p$. Ordering
the roots by modulus permutes columns without changing
this row order.

The entries can be evaluated directly from the gates.
Write $m=M_0(\beta+\pi/2)$ and
$\boldsymbol w_p=b_0b(z_p)\boldsymbol v_p$ for the
output of the hopping layer in a bulk cell. For $N\ge3$, the
corresponding outputs on the first and last cells,
with their cell factors removed, are
\begin{align}
  \boldsymbol w_{L,p}
  &=b_0
    \begin{pmatrix}
      (\boldsymbol v_p)_1\\
      u(\boldsymbol v_p)_2-ivz_p(\boldsymbol v_p)_1
    \end{pmatrix},
  \nonumber\\
  \boldsymbol w_{R,p}
  &=b_0
    \begin{pmatrix}
      u(\boldsymbol v_p)_1-ivz_p^{-1}(\boldsymbol v_p)_2\\
      (\boldsymbol v_p)_2
    \end{pmatrix}.
  \label{eq:floquet-end-hopping}
\end{align}
The unchanged components in these expressions implement
the absent even-bond hopping gate at each end.
Applying the remaining phase gates gives the residuals
\begin{align}
  \boldsymbol e_{L,p}
  &=m
    \begin{pmatrix}
      (\boldsymbol w_{L,p})_1\\
      d_1(\boldsymbol w_{L,p})_2
        +isz_p(\boldsymbol w_p)_1
    \end{pmatrix}
    -f\boldsymbol v_p,
  \nonumber\\
  \boldsymbol e_{R,p}
  &=m
    \begin{pmatrix}
      d_2(\boldsymbol w_{R,p})_1
        -isz_p^{-1}(\boldsymbol w_p)_2\\
      (\boldsymbol w_{R,p})_2
    \end{pmatrix}
    -f\boldsymbol v_p.
  \label{eq:floquet-ends}
\end{align}
Consequently,
\begin{equation}
  E_{\cdot p}(f,N)=
  \begin{pmatrix}
    \boldsymbol e_{L,p}\\
    z_p^{N-1}\boldsymbol e_{R,p}
  \end{pmatrix}.
  \label{eq:floquet-endmatrix}
\end{equation}
The outputs of the hopping layer are computed from each trial vector.

The end-cell equations also cancel the boundary
modifications that could propagate into the neighbouring
cells. To see this, define the changes in the even-bond
hopping-gate outputs by
\begin{align}
  d_{L,p}
  &=(1-u)(\boldsymbol v_p)_1
       +ivz_p^{-1}(\boldsymbol v_p)_2,
  \nonumber\\
  d_{R,p}
  &=(1-u)(\boldsymbol v_p)_2
       +ivz_p(\boldsymbol v_p)_1.
\end{align}
The bulk eigenvalue equation gives
\begin{equation}
  (m^{-1}\boldsymbol e_{L,p})_2=-id_1vd_{L,p},
  \qquad
  (m^{-1}\boldsymbol e_{R,p})_1=-id_2vd_{R,p}.
\end{equation}
Since $d_1v$ and $d_2v$ are nonzero, $Ec=0$ sets the corresponding
superpositions of these changes to zero. Their
contributions to the neighbouring cells therefore
vanish. The remaining component at each end imposes
the absence of the boundary phase gate. Hence the
four equations $Ec=0$ enforce the full finite-chain
eigenvalue equation for the bulk superposition.
The open-chain eigenvalues satisfy $\det E(f,N)=0$,
and its null vectors determine the coefficients $c_p$.

\subsection{Continuum bands and outer roots}

Only the two right-end rows of
Eq.~\eqref{eq:floquet-endmatrix} carry factors
$z_p^{N-1}$. Expanding the determinant along these
rows gives
\begin{equation}
  \det E(f,N)
  =\sum_{p<p'}e_{pp'}(f)(z_pz_{p'})^{N-1}.
  \label{eq:floquet-determinant-expansion}
\end{equation}
If $\{i,j\}$ is the ordered complement of
$\{p,p'\}$, then
\begin{equation}
  e_{pp'}=(-1)^{p+p'+1}
  \det[\boldsymbol e_{L,i},\boldsymbol e_{L,j}]
  \det[\boldsymbol e_{R,p},\boldsymbol e_{R,p'}].
  \label{eq:floquet-boundary-minors}
\end{equation}
Each determinant term takes one entry from each of
the two right-end rows, so it contains exactly two
root factors raised to $N-1$. The coefficients
$e_{pp'}$ do not depend on $N$.

For $|z_1|\le\cdots\le|z_4|$, the two largest pair
factors are $(z_3z_4)^{N-1}$ and
$(z_2z_4)^{N-1}$. Their cancellation requires
\begin{equation}
  \left(\frac{z_3}{z_2}\right)^{N-1}
  =-\frac{e_{24}}{e_{34}},
\end{equation}
and hence
\begin{equation}
  (N-1)\ln\left|\frac{z_3}{z_2}\right|
  =\ln\left|\frac{e_{24}}{e_{34}}\right|.
  \label{eq:floquet-middle-root-balance}
\end{equation}
For continuum bands with finite nonzero minors, the
right-hand side remains finite as $N$ grows. Thus
$|z_2|=|z_3|$ in the thermodynamic limit. The phase
of the same equation quantizes the finite-chain
eigenvalues along the bands. Isolated boundary
eigenvalues can arise from zeros of the leading
minors and are included in the exact equation
$\det E=0$.

At finite $N$, the two middle moduli need not
coincide. Their geometric mean
$\sqrt{|z_2z_3|}$ provides a symmetric finite-size
estimate of the common continuum modulus.

For a continuum mode, normalize
$|c_2|+|c_3|=1$ and write
$\rho=|z_2|=|z_3|$. The left-end equations keep
$c_1$ finite, while the right-end equations give
\begin{equation}
  \begin{pmatrix}
    c_3z_3^{N-1}\\
    c_4z_4^{N-1}
  \end{pmatrix}
  =
  -[\boldsymbol e_{R,3},\boldsymbol e_{R,4}]^{-1}
   \sum_{p=1}^{2}
   \boldsymbol e_{R,p}c_pz_p^{N-1}.
\end{equation}
For finite nonzero boundary minors, this implies
\begin{equation}
  |c_4|
  =O\!\left[
    \left(\frac{\rho}{|z_4|}\right)^{N-1}
  \right].
\end{equation}
At cell $j$, its contribution relative to the
middle-root envelope consequently satisfies
\begin{equation}
  \frac{|c_4z_4^{j-1}|}{\rho^{j-1}}
  =O\!\left[
    \left(\frac{\rho}{|z_4|}\right)^{N-j}
  \right].
  \label{eq:floquet-outer-root}
\end{equation}
The largest-root contribution can be comparable to the middle roots at the right end, but is exponentially suppressed towards the interior. The relative contribution from $z_1$ is
$O[(|z_1|/\rho)^{j-1}]$.
The two outer roots therefore supply the end
profiles, while $\rho^{j-1}$ determines the
envelope extending into the chain.

\subsection{Localization estimate and cubic correction}

Dropping the $z^{\pm2}$ terms in
Eq.~\eqref{eq:floquet-laurent} gives
\begin{equation}
  A_\beta z^2
  -\left(2d_1d_2u^2-f-\frac{c^2}{f}\right)z+B_\beta=0.
  \label{eq:floquet-quadratic-estimate}
\end{equation}
The product of the two roots is $B_\beta/A_\beta$.
Their equal-modulus condition therefore gives
\begin{equation}
  \rho_\beta=\sqrt{\left|\frac{B_\beta}{A_\beta}\right|}.
  \label{eq:floquet-general-growth-estimate}
\end{equation}
At balanced mixing, $d_1=d_2=a=(1+c)/2$ and
$s=b=(1-c)/2$, so $A_{\pi/4}=(av-bu)^2$ and
$B_{\pi/4}=(av+bu)^2$. This gives Eq.~\eqref{eq:rho}.
The neglected terms must be small at the relevant spatial modulus;
their coefficients alone do not control the approximation when $\rho$ is large.
In particular, the balanced estimate fails near $av=bu$.

For right-localized modes, retaining the $z^2$ term in the trace gives
the spatial cubic
\begin{equation}
  R_\beta z^3-A_\beta z^2
  +\left(2d_1d_2u^2-f-\frac{c^2}{f}\right)z-B_\beta=0.
  \label{eq:floquet-spatial-cubic}
\end{equation}
The omitted $z^{-2}$ term is smaller than the retained $z^2$ term by
$\rho^{-4}$. The two smallest-modulus roots of this cubic continue the
middle roots of the full quartic. Their equal-modulus condition
determines the corrected continuum bands.

At balanced mixing and the parameters of Fig.~\ref{fig:coh}(c), the
middle-root pair on these bands is complex conjugate and can be written
as $z_{2,3}=\rho e^{\pm iq}$, with $0\le q\le\pi$.
Thus $q$ parametrizes the phase of the spatial roots along a continuum band.
Subtracting $t_\beta(z_2)=t_\beta(z_3)$ gives
\begin{equation}
  2R_\beta\cos q\,(\rho^4-1)-A_\beta\rho^3+B_\beta\rho=0,
  \label{eq:floquet-exact-growth}
\end{equation}
whereas the cubic approximation gives
\begin{equation}
  2R_\beta\cos q\,\rho^3-A_\beta\rho^2+B_\beta=0.
  \label{eq:rho-cubic}
\end{equation}
The required branch is continuous from
$\rho(\pi/2)=\sqrt{|B_\beta/A_\beta|}$ and corresponds to the middle-root
pair of the full quartic.

The identity $t_{-\beta}(z)=t_\beta(z^{-1})$ gives the opposite
localization edge by inversion.

At repeated spatial roots, the additional bulk solutions follow from
the corresponding limits and derivatives of $z^{j-1}\boldsymbol v(z)$.

\subsection{Continuous-time boundaries and sign wall}

For $|\chi_\beta|<h$, the similarity in Sec.~\ref{sec:gauge} gives reciprocal hopping $-i\sqrt{h^2-\chi_\beta^2}$ while preserving the physical end diagonals $-D\cos^2\beta$ and $-D\sin^2\beta$. This is the Hatano--Nelson reduction with the end potentials fixed by the omitted bond~\cite{hatano1997,hatano1997b}. For the wall, changing $\beta_\ell$ to $-\beta_\ell$ preserves every diagonal and opposite-hopping product. The wall similarity therefore yields the same reciprocal open-chain matrix as uniform $\beta$, proving the isospectrality and the two-index envelope stated in Sec.~\ref{sec:gauge}.

\section{Momentum relaxation and transport}
\label{app:transport}

\subsection{Momentum redistribution}

With $A_\beta(q)=\cos\beta-e^{i(q-\alpha)}\sin\beta$, the Fourier coefficients of the orbital occupation are
\begin{equation}
 (P_\ell)_{qq'}=\frac{e^{i(q'-q)\ell}}{L}A_\beta(q)^*A_\beta(q').
\end{equation}
Summation over $\ell$ conserves $q-q'$. The momentum occupations therefore close, with kernel
\begin{equation}
 W_{pq}=\frac{2D}{L}|A_\beta(p)|^2|A_\beta(q)|^2.
\end{equation}
Since $\sum_p|A_\beta(p)|^2=L$, the loss coefficient is $\Gamma_\beta(q)=2D|A_\beta(q)|^2$. Self-transfer cancels between gain and loss, so the rate to other momenta is $\Gamma_\beta(q)-W_{qq}$.

At balanced mixing, $\Gamma(q)=2D[1-\cos(q-\alpha)]$. Close to $q_d=\alpha$, it is $D(q-q_d)^2+O[(q-q_d)^4]$, whereas the gain into that interval has an additional factor $(q-q_d)^2$. The surviving interval has weight $\int dq\,e^{-Dt(q-q_d)^2}/(2\pi)=(4\pi Dt)^{-1/2}$, giving the current tail in Eq.~\eqref{eq:Jt}. The discrete momentum spacing sets its finite-ring cutoff.
\subsection{Continuous-time density propagator and moment}

Set $\alpha=-\pi/2$ and $\beta=\pi/4$. For a source at the origin on an infinite chain, let
$\chi(k,t)=\sum_xe^{-ikx}p_x(t)$ and
$m(k,q,t)=L G_{q+k/2,q-k/2}(t)$, so that
$m(k,q,0)=1$ and $\chi=\langle m\rangle_q$; here $\langle\cdot\rangle_q$ denotes uniform momentum averaging. The full reduced equation, including recycling, is
\begin{align}
  \partial_t m
  &=-[2D+b(k)\sin q]m\nonumber\\
  &\quad+2D[c_k+\sin q]
    \big\langle[c_k+\sin q']m(k,q',t)\big\rangle_{q'},\\
  c_k&=\cos(k/2),\qquad
  b(k)=2D\cos(k/2)-4ih\sin(k/2).
\end{align}
For $\operatorname{Re}s>0$, write
\begin{align}
  z&=s+2D,\qquad R=\sqrt{z-b}\sqrt{z+b},\nonumber\\
  J_1&=\frac{c_k-b/(z+R)}R,\nonumber\\
  J_2&=\frac{c_k^2-2c_kb/(z+R)+z/(z+R)}R.
\end{align}
Solving the one scalar self-consistency equation gives
\begin{equation}
  \widetilde\chi(k,s)
  =\frac1R+\frac{2D J_1^2}{1-2D J_2}.
  \label{eq:density-resolvent}
\end{equation}
The square roots are continued from the positive real Laplace half-plane. At $k=0$ the result is $1/s$. Its first derivative vanishes. The second derivative gives Eq.~\eqref{eq:x2}. In Laplace space the velocity correlation is
\begin{equation}
 \widetilde C_v(s)=\frac{h^2}{D}\left(\sqrt{\frac{s+4D}{s}}-1\right).
\end{equation}
Inverting this transform gives
\begin{equation}
  C_v(t)=2h^2e^{-2Dt}[I_0(2Dt)+I_1(2Dt)]
  \simeq\frac{2h^2}{\sqrt{\pi Dt}}.
\end{equation}
Expanding the transform near $s=0$ also fixes the first correction,
\begin{equation}
 \langle x^2\rangle(t)=\frac{16h^2}{3\sqrt{\pi D}}t^{3/2}
 +(D-2h^2/D)t+O(t^{1/2}).
\end{equation}
The direct second derivative of the noise term gives $Dt$. This also follows from the exact identity $\mathcal K_k\mathbf1=-2D\sin^2(k/2)\mathbf1$ for the dissipative momentum-difference generator.

\subsection{Central scaling}

In the limit $s=O(|k|^{3/2})$, the denominator of Eq.~\eqref{eq:density-resolvent} expands as
\begin{equation}
  1-2D J_2
  =\frac{s}{2D}-\frac{(s+2ihk)^{3/2}}{4D^{3/2}}
    +O(k^2).
\end{equation}
Its hydrodynamic pole is
\begin{equation}
  s_*(k)=-\frac{h^{3/2}}{\sqrt D}|k|^{3/2}
          [1-i\operatorname{sgn}(k)]+O(k^2).
\end{equation}
The residue tends to one. Therefore $\chi(k,t)\to e^{s_*(k)t}$ at fixed $kt^{2/3}$, which gives Eqs.~\eqref{eq:levy-density-scaling} and~\eqref{eq:levy-characteristic}. The stable central limit has no finite second moment; the finite-velocity front cuts off its tail in the full propagator and yields the different moment exponent in Eq.~\eqref{eq:x2}.
\subsection{Finite-period kinetic equation}

For the circuit at $\alpha=-\pi/2$, use the unitary cell Fourier transform $\hat c_{k,a}=N^{-1/2}\sum_{j=0}^{N-1}e^{-ikj}\hat c_{2j+1+a}$, with $a=0,1$, $N=L/2$ and $k=2\pi s/N$. The $2\times2$ correlation blocks are $G_{kk'}$. The orbital coefficient vectors for within-cell and connecting bonds are
\begin{equation}
 p^{\rm o}=\begin{pmatrix}\cos\beta\\i\sin\beta\end{pmatrix},
 \qquad p^{\rm e}_k=\begin{pmatrix}ie^{-ik}\sin\beta\\\cos\beta\end{pmatrix}.
\end{equation}
For either bond set, write $p_k$ for its coefficient vector and $M_k=\mathds1-(1-\cos\theta)p_kp_k^\dagger$. Fourier transformation of the recycling term gives the exact phase-step map
\begin{align}
 G_{kk'}\mapsto{}&M_kG_{kk'}M_{k'}^\dagger\nonumber\\
 &+\frac{\sin^2\theta}{N}p_kp_{k'}^\dagger
 \sum_{q-q'=k-k'}p_q^\dagger G_{qq'}p_{q'}.
 \label{eq:hkappa}
\end{align}
For the diagonal blocks $g_k=G_{kk}$ this is
\begin{equation}
 \begin{aligned}
 g_k&\mapsto M_kg_kM_k^\dagger
 +\frac{\sin^2\theta}{N}n_{\rm orb}p_kp_k^\dagger,\\
 n_{\rm orb}&=\sum_qp_q^\dagger g_qp_q.
 \end{aligned}
 \label{eq:blockrec}
\end{equation}
Hopping steps give $G_{kk'}\mapsto b_kG_{kk'}b_{k'}^\dagger$ for connecting bonds and the same expression with $b_0$ for within-cell bonds. These steps compose in the order of Eq.~\eqref{eq:Phi}. They conserve $\sum_k\operatorname{tr}g_k$ and leave $g_k=\nu\mathds1$ stationary.

\subsection{Circuit moments and dark-branch curvature}

For a source in cell zero, measure displacements as $x=2j+a-x_0$, where $x_0=0,1$ for a site source and $x_0=1/2$ for an equally weighted cell source. Defining $h_\kappa(k)=G_{k,k-2\kappa}$ gives
\begin{align}
 \chi_n(\kappa)&=\sum_{a=0}^1e^{-i\kappa(a-x_0)}
 \sum_k[h_{\kappa,n}(k)]_{aa},\nonumber\\
 M_2(n)&=-\chi_n''(0).
\end{align}
The momentum-difference map~\eqref{eq:hkappa} defines the continuous interpolation at $\kappa=0$ on the infinite chain. Write its complete period as $\mathcal K_\kappa=\mathcal K_0+\kappa\mathcal K_1+\kappa^2\mathcal K_2+O(\kappa^3)$. Its derivatives obey
\begin{align}
 h_{n+1}&=\mathcal K_0h_n,\nonumber\\
 h'_{n+1}&=\mathcal K_0h'_n+\mathcal K_1h_n,\nonumber\\
 h''_{n+1}&=\mathcal K_0h''_n+2\mathcal K_1h'_n+2\mathcal K_2h_n,
\end{align}
where primes denote $\kappa$ derivatives at zero and $h_n=h_{0,n}$. Differentiating the characteristic function includes the positions within each cell.

At balanced mixing, differentiating $f_d+\cos^2\theta/f_d=t_{\pi/4}(k)$ at $k_d=-\pi$ gives the curvature in Eq.~\eqref{eq:curv},
\begin{equation}
 c=\frac{\sin^4(\theta/2)[1+2\sin^2\phi]
 +\tfrac12(1+\cos^2\theta)\sin^4\phi}{\sin^2\theta}.
 \label{eq:curv-explicit}
\end{equation}
Since $F_{k_d}$ has operator norm at most one, its right eigenvector with eigenvalue one is also a left eigenvector. Its orthogonality to both orbital coefficient vectors makes the returned weight vanish as $(k-k_d)^2$, while the survival probability is $e^{-2cn(k-k_d)^2}$. A site source or an equally weighted cell source has branch weight $1/2$ at $k_d$. The surviving weight is therefore
\begin{equation}
 w_{\rm f}(n)\simeq\frac1{4\sqrt{2\pi cn}}.
\end{equation}
For the second moment we average the two possible starting sites in the initial cell. Normalize the zero-momentum-difference block of this preparation to $\mathds1$ and write
$\mathcal T(g)=\tfrac12\int_{-\pi}^{\pi}(dk/2\pi)\operatorname{tr}g_k$
for the normalized trace. Then $\mathcal K_0\mathds1=\mathds1$ and $\mathcal T\mathcal K_0=\mathcal T$. The first derivative satisfies $\mathcal T\mathcal K_1\mathds1=0$: each sublayer leaves the uniform state unchanged and has equal transition probabilities in the two directions on each bond. The two first-derivative insertions in the moment recursion give the velocity correlation with generating function
\begin{equation}
  C(z)=-\mathcal T\mathcal K_1(1-z\mathcal K_0)^{-1}
        \mathcal K_1\mathds1 .
  \label{eq:circuit-velocity-resolvent}
\end{equation}

Write $\mathcal K_0=\mathcal M+\mathcal U\mathcal V$, where $(\mathcal Mg)_k=F_kg_kF_k^\dagger$ and $\mathcal U\mathcal V$ collects the recycling terms. This correction has rank at most two: each phase sublayer contributes one momentum sum in Eq.~\eqref{eq:blockrec}. Its input and output overlaps with the dark branch of $\mathcal M$ both vanish at least quadratically in $k-k_d$. Set $R_0(z)=(1-z\mathcal M)^{-1}$ and $Q(z)=\mathds1-z\mathcal V R_0(z)\mathcal U$. The resolvent identity gives
\begin{equation}
  (1-z\mathcal K_0)^{-1}
  =R_0(z)+zR_0(z)\mathcal UQ(z)^{-1}\mathcal V R_0(z).
\end{equation}
The quadratic overlaps make $Q(z)$ differentiable at $z=1$, with its first nonanalytic correction of order $(1-z)^{3/2}$. Its right and left null vectors are $\mathcal V\mathds1$ and $\mathcal T\mathcal U$, from stationarity and trace preservation. This null space is one dimensional: a fixed block must commute with the bond projectors, whose overlapping orbitals span the one-particle space apart from the isolated dark momentum. Commuting with these projectors forces a common eigenvalue on the orbitals. The null direction gives a simple pole: its left and right vectors contract $Q(z)$ to
$(1-z)\mathcal T(1-\mathcal M)R_0(z)\mathds1$, which tends to $1-z$ to leading order.

Both factors coupling this pole to $C(z)$ vanish at $z=1$. Indeed, $R_0(1)\mathcal U\mathcal V\mathds1=\mathds1$ and $\mathcal T\mathcal U\mathcal V R_0(1)=\mathcal T$, and the remaining factor on either side is $\mathcal T\mathcal K_1\mathds1=0$. Near $z=1$ these two couplings are $O(\sqrt{1-z})$, as follows by integrating the quadratic overlaps against the dark-branch denominator $1-z+2c(k-k_d)^2$. The pole in the recycling term therefore contributes a finite constant with an $O(\sqrt{1-z})$ correction, rather than a $(1-z)^{-1/2}$ divergence.

The singular term in Eq.~\eqref{eq:circuit-velocity-resolvent} comes from $R_0(z)$. At $k_d$, each derivative insertion on the dark branch gives $-iv_d^{\rm F}$ from Eq.~\eqref{eq:curv}; a first derivative of a recycling factor still has zero overlap there. Thus the leading singularity, with the dark branch carrying half the uniform weight, is
\begin{equation}
  C(z)\sim
    \frac{(v_d^{\rm F})^2}{4\sqrt{2c}}(1-z)^{-1/2}.
\end{equation}
This gives the long-lag coefficient $(v_d^{\rm F})^2/[4\sqrt{2\pi c\,s}]$ at lag $s$. Its double sum produces the $n^{3/2}$ term in Eq.~\eqref{eq:x2F}. The finite part and the square-root correction in $C(z)$ give contributions of order $n$ and $n^{1/2}$, respectively. On a finite ring the algebraic regime requires $2cn(2\pi/N)^2\ll1$.

The cell moment $\sum_jj^2p^{\rm cell}_j$ has one quarter of the leading site-moment coefficient. This is the normalization used in Fig.~\ref{fig:transport}(b); positions within a cell affect subleading terms.

\section{Measurements, interactions, and numerical methods}
\label{app:readout}

\subsection{Stationary correlations and differential readout}

For bilinears $\hat O_A=\sum_{mn}A_{mn}\hat c_m^\dagger\hat c_n$ and $\hat O_B=\sum_{mn}B_{mn}\hat c_m^\dagger\hat c_n$, contraction in the uniform product state gives
\begin{equation}
 \langle\hat O_A\hat O_B\rangle_\nu
 -\langle\hat O_A\rangle_\nu\langle\hat O_B\rangle_\nu
 =\nu(1-\nu)\operatorname{tr}(AB).
 \label{eq:stationary-contraction}
\end{equation}
In the maximally mixed state at fixed $N$, this becomes
\begin{align}
 &\langle\hat O_A\hat O_B\rangle_N
 -\langle\hat O_A\rangle_N\langle\hat O_B\rangle_N\nonumber\\
 &\qquad=\frac{N(L-N)}{L(L-1)}
 \left[\operatorname{tr}(AB)
 -\frac{\operatorname{tr}A\operatorname{tr}B}{L}\right].
\end{align}
For noninteracting evolution, the adjoint preserves bilinears. Applying these identities to the traceless bond matrices gives Eq.~\eqref{eq:corr} and its fixed-$N$ prefactor. Expanding that trace with $U=F^n$ and using $U^*_{mn}=(-1)^{m+n}U_{mn}$ gives the determinant in Eq.~\eqref{eq:circuit-bond-correlation}.

For the density readout, write $\mathcal E_t^\dagger(\hat n_x)=\sum_{mn}A^{(x)}_{mn}(t)\hat c_m^\dagger\hat c_n$. Here $\mathcal E_t$ is the continuous channel, or the period channel with $t$ replaced by $n$. Unitarity in each realization gives $\operatorname{tr}A^{(x)}=1$, and duality gives $A^{(x)}_{yy}=p_{x\leftarrow y}$. Equation~\eqref{eq:stationary-contraction} then proves Eq.~\eqref{eq:density-structure-factor}. At fixed $N$,
\begin{equation}
 S^{(N)}_{xy}(t)=\frac{N(L-N)}{L(L-1)}
 \left[p_{x\leftarrow y}(t)-\frac1L\right].
\end{equation}
For the cell density $\hat N_j=\hat n_{2j-1}+\hat n_{2j}$, summing over both source and detected sites gives $2\nu(1-\nu)p^{\rm cell}_{j\leftarrow j_0}$, where the normalized cell propagator averages the two source sites.

A projective measurement $\hat K=\sum_\lambda\lambda\hat\Pi_\lambda$ in a state commuting with $\hat K$ gives the outcome-weighted operator $\sum_\lambda\lambda\hat\Pi_\lambda\rho\hat\Pi_\lambda=\hat K\rho$. This proves the sequential-measurement interpretation. The paired preparations isolate the same response by linearity.

For the continuous-time directional ratio, set $Q=S^{-1}XS$ with $S_\ell=e^{\kappa_\beta\ell/2}$. Reflection-symmetric end damping makes $Q$ commute with reflection. The reciprocal evolution therefore preserves the reflection parity of a centred source coherence. Transforming back multiplies the two translated coherences by factors whose ratio is $e^{2\kappa_\beta\Delta R}$, proving Eq.~\eqref{eq:ratio}. The open chain has this symmetry at balanced mixing; the bulk relation applies at general mixing before end effects contribute appreciably.

\subsection{Sampling}
\label{app:sampling}

For the product $Y$ of two bond outcomes, $\mathbb E[Y^2]\le2\nu(1-\nu)$. Thus $M$ independent trials have standard error at most $\sqrt{2\nu(1-\nu)/M}$. At fixed $N$, replace $\nu(1-\nu)$ by $N(L-N)/[L(L-1)]$. For independent estimates of $C_\pm$ and $\hat\kappa_R=(2R)^{-1}\log(\hat C_+/\hat C_-)$,
\begin{equation}
 \operatorname{Var}(\hat\kappa_R)\simeq\frac1{4R^2}
 \left[\frac{\operatorname{Var}(\hat C_+)}{C_+^2}
 +\frac{\operatorname{Var}(\hat C_-)}{C_-^2}\right].
\end{equation}
Correlated estimates add $-2\operatorname{Cov}(\hat C_+,\hat C_-)/(4R^2C_+C_-)$.

\subsection{Interaction-reversal symmetry}
\label{app:int}

The stationary states $\rho_N$ and $\rho_\nu$ commute with every number-conserving gate, so the sequential bond readout also applies with interactions. Define $\hat Z=\exp[i\pi\sum_\ell\ell\hat n_\ell]$. At $\alpha=-\pi/2$, complex conjugation followed by $\hat Z$ reverses $\hat H_0$ and $\hat K_\ell$, while preserving the density interaction and each orbital occupation. For any operator $Y$,
\begin{equation}
 \hat Z[\mathcal L_V(Y)]^*\hat Z^\dagger
 =\mathcal L_{-V}(\hat ZY^*\hat Z^\dagger).
\end{equation}
The two bond operators each contribute a minus sign. Since the measured correlation is real, $C_\pm(t;V)=C_\pm(t;-V)$. The same operation maps each interacting circuit gate at $V$ to that at $-V$ and reverses the phase-gate signs, leaving their distribution invariant. At fixed time or period on a finite chain,
\begin{equation}
 C_\pm(V)=C_\pm(0)+V^2C_\pm^{(2)}+O(V^4).
 \label{eq:evenV}
\end{equation}

\subsection{Independent onsite phase control}

An onsite phase gate $e^{-i\sigma\vartheta\hat n_\ell}$ has coefficient projector $(E_\ell)_{mn}=\delta_{m\ell}\delta_{n\ell}$. Since $\operatorname{tr}(E_\ell G^{\mathrm{coh}})=0$, a complete independent onsite layer gives $F_{\rm on}=\cos\vartheta F$, preserving the coherence eigenvectors for $\cos\vartheta\ne0$. Continuous onsite noise gives $X_{\rm on}=X-D_{\rm on}\mathds1$ on this sector and $\mathcal L_{\rm on}^\dagger(\hat n_q)=2D_{\rm on}(\hat N/L-\hat n_q)$. It therefore removes the conserved dark occupation while preserving coherence localization.

\subsection{Numerical methods}
\label{app:num}

All noninteracting figures use the exact reduced equations. Circuit and Hamiltonian parameters are compared using
\begin{equation}
 \phi=h\tau,\qquad \cos\theta=e^{-D\tau}.
 \label{eq:match}
\end{equation}
Figure parameters and source positions are specified in the captions. In Fig.~\ref{fig:one}(c), the density profiles for Hamiltonian hopping use exponential action of the reduced generator. In Fig.~\ref{fig:one}(b), the phase in $e^{i\varphi}H+e^{-i\varphi}H^\dagger$ maximizes its Frobenius norm.

Open-chain right eigenvectors are obtained after a diagonal similarity transformation removes the estimated exponential envelope, which is restored after diagonalization. Figure~\ref{fig:coh}(c) uses $\sqrt{|z_2z_3|}$ at finite size; its cubic error compares Eqs.~\eqref{eq:floquet-exact-growth} and~\eqref{eq:rho-cubic}. Figure~\ref{fig:wall}(c) uses $241$ mixing angles; Fig.~\ref{fig:wall}(d) averages all $780$ coherence eigenmatrices, each normalized by its Frobenius norm.

For interacting bond correlations, the propagated operator is $\hat K_{\ell_0}/d_N$, with $d_N=\binom{L}{N}$. The circuit applies the exact interacting gates and sign-averaged phase channels. Continuous time uses exponential action of a sparse generator for $L\le10$ and a matrix-free generator for $L=12,14$. The fixed-sector dimensions are $20,70,252,924,3432$ for $L=6,8,10,12,14$, respectively. The noninteracting values use $F^n$ or $e^{Xt}$ directly.

The transport profiles use numerical inversion of Eq.~\eqref{eq:density-resolvent} in continuous time and Eq.~\eqref{eq:hkappa} for the circuit. The circuit momentum integral uses $1024$ points; doubling this changes the tested characteristic functions by less than $1.3\times10^{-14}$. Continuous moments use the exact Bessel-function identity. The gate-circuit cell moment in Fig.~\ref{fig:transport}(b) follows by differentiating the momentum-difference map twice at zero momentum difference. Medians and interquartile widths are evaluated separately for each density and for the stable law. The continuous width exponent between $ht=4096$ and $16384$ is $0.6632$; the circuit exponent between $n=1024$ and $4096$ is $0.6089$. The analytical stable scaling limit established in Appendix~\ref{app:transport} concerns continuous time.

\bibliography{chiral_refs}

\end{document}